\documentclass[a4paper]{article}
\usepackage{a4wide}
\usepackage{graphicx}
\usepackage{amsmath,amsthm}
\usepackage{dsfont}
\usepackage{todonotes}
\usepackage{tcolorbox}
\usepackage{tabularx}
\usepackage{framed}
\usepackage{comment}
\usepackage{amssymb}
\usepackage{thm-restate}
\usepackage{subcaption}
\usepackage{tikz}
\usetikzlibrary{calc, arrows.meta}
\usepackage[capitalize,noabbrev]{cleveref}

\newcommand{\threearrows}{%
\begin{tikzpicture}[overlay,yshift=.09cm,xshift=.09cm]%
\draw[->] (0,0) -- (0,.2);%
\draw[->] (0,0) -- (0,-.2);%
\draw[->] (0,0) -- (.2,0);%
\end{tikzpicture}%
}

\newcommand{\rightdownarrow}{%
\begin{tikzpicture}[overlay,yshift=.15cm,xshift=.07cm]%
\draw[->] (0,0) -- (.2,0);%
\draw[->] (0,0) -- (0,-.2);%
\end{tikzpicture}%
}

\newcommand{\calS}{\mathcal S}

\newcommand{\calB}{\mathcal B}
\newcommand{\calV}{\mathcal V}
\newcommand{\calH}{\mathcal H}
\newcommand{\calC}{\mathcal C}  
\newcommand{\calO}{\mathcal O}
\newcommand{\RRE}{\textnormal{\textsc{Runaway Rectangle Escape}}}
\newcommand{\dRRE}{\textnormal{\textsc{Runaway Rectangle Escape}}}
\newcommand{\dDRRE}{\dRRE($\downarrow$)}
\newcommand{\dUDRRE}{\dRRE($\updownarrow$)}
\newcommand{\dLRRRE}{\dRRE($\leftrightarrow$)}
\newcommand{\dULRRE}{\dRRE(\rightdownarrow{}\ \ )}
\newcommand{\dULDRRE}{\dRRE(\threearrows{}\ \ )}

\newcommand{\add}[2]{A_{#2}(#1)}

\DeclareMathOperator{\poly}{poly}

\title{Parameterized Complexity of Runaway Rectangle Escape}
\author{Matthias Bentert \and Amelie Heindl \and Erik Tadewaldt \and Shengzhe Wang}
\date{}

\newcommand{\bound}{\ensuremath{\mathcal{B}}}

\newlength{\RoundedBoxWidth}
\newsavebox{\GrayRoundedBox}
\newenvironment{GrayBox}[1]%
   {\setlength{\RoundedBoxWidth}{.93\textwidth}
    \def\boxheading{#1}
    \begin{lrbox}{\GrayRoundedBox}
       \begin{minipage}{\RoundedBoxWidth}}%
   {   \end{minipage}
    \end{lrbox}
    \begin{center}
    \begin{tikzpicture}%
       \node(Text)[draw=black!20,fill=white,rounded corners,%
             inner sep=2ex,text width=\RoundedBoxWidth]%
             {\usebox{\GrayRoundedBox}};
        \coordinate(x) at (current bounding box.north west);
        \node [draw=white,rectangle,inner sep=3pt,anchor=north west,fill=white] 
        at ($(x)+(6pt,.75em)$) {\boxheading};
    \end{tikzpicture}
    \end{center}}
    
\newenvironment{defproblemx}[2][]{
    \noindent\ignorespaces%
    \FrameSep=6pt%
    \parindent=0pt%
    \vspace*{-1.5em}
    \begin{GrayBox}{\textsc{#2}}%
    \begin{tabular*}{\textwidth}{@{\hspace{.1em}} >{\itshape} p{1.2cm} p{0.86\textwidth} @{}}%
    }{
    \end{tabular*}%
    \end{GrayBox}%
    \ignorespacesafterend
}  

\newcommand{\defproblem}[3]{
  \begin{defproblemx}{#1}
    Input:  & #2 \\
    Question: & #3
  \end{defproblemx}
}%

\newcommand{\cellsscale}{0.8}

\newtheorem{observation}{Observation}

\DeclareMathOperator{\dcls}{\delta_{cls}}
\DeclareMathOperator{\dgrid}{\delta_{\#}}
\DeclareMathOperator{\nurow}{\nu_{row}}
\DeclareMathOperator{\nucol}{\nu_{col}}

\begin{document}

\maketitle

\begin{abstract}
    In \textsc{Rectangle Escape}, we are given a set of $n$ axis-parallel rectangles contained in a bounding rectangle~$\bound$ and are asked to extend each rectangle to one of the four sides of~$\bound$ while minimizing the density, that is, the maximum number of rectangles covering any one point.
    Ma, Kong, Wong, and Young [ASP-DAC~'11] introduced \textsc{Rectangle Escape} to model bus escape routing in printed circuit board design and their work was followed by a series of other algorithmic results.
    Basu Roy, Govindarajan, Misra, and Shetty~[CCCG~'14] introduced
    \textsc{Runaway Rectangle Escape}. Here one is given a density bound~$d$
    and is asked whether at least~$k$ rectangles can be extended without exceeding
    this bound.
    They observed that the problem is NP-hard for any~$d \geq 2$ and showed that it is fixed-parameter tractable for the parameter~$k$ whenever the input density is at most~$d-1$, that is, at most~$d-1$ input rectangles intersect in a common point. 
    Notably, they always assumed~$d$ to be a constant.
    They explicitly left open the case where~$d$ input rectangles intersect in a common point.

    We answer their question in the affirmative by designing a~$(d+1)^{O(d^2k^8)} n^{O(d)}d\log (d+1)$-time algorithm that does not assume the input density to be at most~$d-1$.
    We then also study the case where~$d$ is not a constant and observe that the algorithm for input density at most~$d-1$ still achieves fixed-parameter tractability.
    We do this by showing that in any non-trivial instance, it holds that~$d < k$.
    Surprisingly, if we do not assume~$d$ to be a constant and allow the input instance to already have density~$d$, then the problem becomes W[1]-hard for the parameter~$k$.
    Since we may assume~$d < k$, this then also shows W[1]-hardness for~$d$ in this setting.
    Both of these hardness results even hold for the problem variant where all chosen rectangles have to be extended to the bottom.
    Finally, we consider the case of~$d=1$.
    It is known that this problem is polynomial-time solvable and, to the best of our knowledge, the currently fastest algorithm takes~$O(n^2 \log^3 n \log \log n)$ time.
    We improve this to~$O(\frac{n^2 \poly(\log \log n)}{\log^2 n}) \subseteq o(n^2)$ using an algorithm by Chan for computing the maximum density in a constructed set of~$4$-dimensional rectangles [FOCS~'13].
\end{abstract}

\section{Introduction}

\begin{figure}[t]
    \centering
    \definecolor{BusOneInk}{HTML}{205C87}
    \definecolor{BusOneWash}{HTML}{DCECF5}
    \definecolor{BusTwoInk}{HTML}{995020}
    \definecolor{BusTwoWash}{HTML}{FAE6CF}
    \definecolor{BusFrame}{HTML}{48494D}
    \definecolor{BusPin}{HTML}{ADB1B5}
    \definecolor{BusHatch}{HTML}{625B54}
    \definecolor{BusOverlap}{HTML}{EDE3D7}
    \begin{tikzpicture}[
        x=3.85mm,y=3.85mm,
        line cap=round,line join=round,
        every node/.style={inner sep=0pt,outer sep=0pt},
        bus frame/.style={draw=BusFrame,line width=.55pt},
        bus box/.style={line width=.75pt},
        pin box/.style={densely dashed,line width=.40pt},
        wire/.style={line width=.65pt},
        projection/.style={line width=.45pt},
        direction/.style={->,>=stealth,line width=.78pt},
        bus label/.style={font=\normalfont\fontsize{9}{10}\selectfont},
        panel label/.style={font=\normalfont\fontsize{8}{10}\selectfont,
                            text=black,anchor=base}
    ]
      \begin{scope}
        \foreach \x in {1,...,9}
          \foreach \y in {1,...,7}
            \fill[BusPin] (\x,\y) circle[radius=.58pt];
        \draw[BusOneInk,pin box] (2,2) rectangle (4,4);
        \draw[BusTwoInk,pin box] (6,5) rectangle (8,6);
        \draw[BusOneInk,wire] (2,2) -- (2.34,2.34) -- (10,2.34);
        \draw[BusOneInk,wire] (4,3) -- (4.28,3.28) -- (10,3.28);
        \draw[BusOneInk,wire] (3,4) -- (3.32,3.68) -- (10,3.68);
        \draw[BusTwoInk,wire] (6,5) -- (6.32,5.32) -- (6.32,8);
        \draw[BusTwoInk,wire] (7,6) -- (6.75,6.25) -- (6.75,8);
        \draw[BusTwoInk,wire] (8,5) -- (7.66,5.34) -- (7.66,8);
        \foreach \pin in {(2,2),(4,3),(3,4)}
          \fill[BusOneInk] \pin circle[radius=1.48pt];
        \foreach \pin in {(6,5),(7,6),(8,5)}
          \fill[BusTwoInk] \pin circle[radius=1.48pt];
        \node[bus label,BusOneInk,anchor=east] at (1.84,3.53) {$b_1$};
        \node[bus label,BusTwoInk,anchor=east] at (5.82,5.52) {$b_2$};
        \draw[bus frame] (0,0) rectangle (10,8);
      \end{scope}
    
      \def\busModelBoxes{%
        \draw[BusOneInk,bus box,fill=white] (2,2) rectangle (4,4);
        \draw[BusTwoInk,bus box,fill=white] (6,5) rectangle (8,6);
        \node[bus label,BusOneInk] at (3,3) {$R_1$};
        \node[bus label,BusTwoInk] at (7,5.50) {$R_2$};
        \draw[bus frame] (0,0) rectangle (10,8);
        \draw[BusOneInk,direction] (8.42,3) -- (9.73,3);
      }
    
      \begin{scope}[shift={(11.25,0)}]
        \draw[BusOneInk,projection,fill=BusOneWash] (4,2) rectangle (10,4);
        \draw[BusTwoInk,projection,fill=BusTwoWash] (6,6) rectangle (8,8);
        \busModelBoxes
        \draw[BusTwoInk,direction] (7,6.35) -- (7,7.73);
      \end{scope}
    
      \begin{scope}[shift={(22.50,0)}]
        \fill[BusOneWash] (4,2) rectangle (10,4);
        \fill[BusTwoWash] (6,0) rectangle (8,5);
        \begin{scope}
          \clip (6,2) rectangle (8,4);
          \fill[BusOverlap] (6,2) rectangle (8,4);
          \foreach \h in {3.8,4.2,...,8.2}
            \draw[BusHatch,line width=.36pt] (\h,2) -- ++(2,2);
        \end{scope}
        \draw[BusOneInk,projection] (4,2) rectangle (10,4);
        \draw[BusTwoInk,projection] (6,0) rectangle (8,5);
        \busModelBoxes
        \draw[BusTwoInk,direction] (7,1.66) -- (7,.27);
      \end{scope}
    \end{tikzpicture}
    \caption{The left shows an example of two buses that are connected to the boundary of~$\bound$. The middle shows the corresponding solution of the equivalent instance of \textsc{Rectangle Escape} (with maximum density one). The right side shows a different solution in which the maximum density is two.}
    \label{fig:bus-escape-model}
\end{figure}
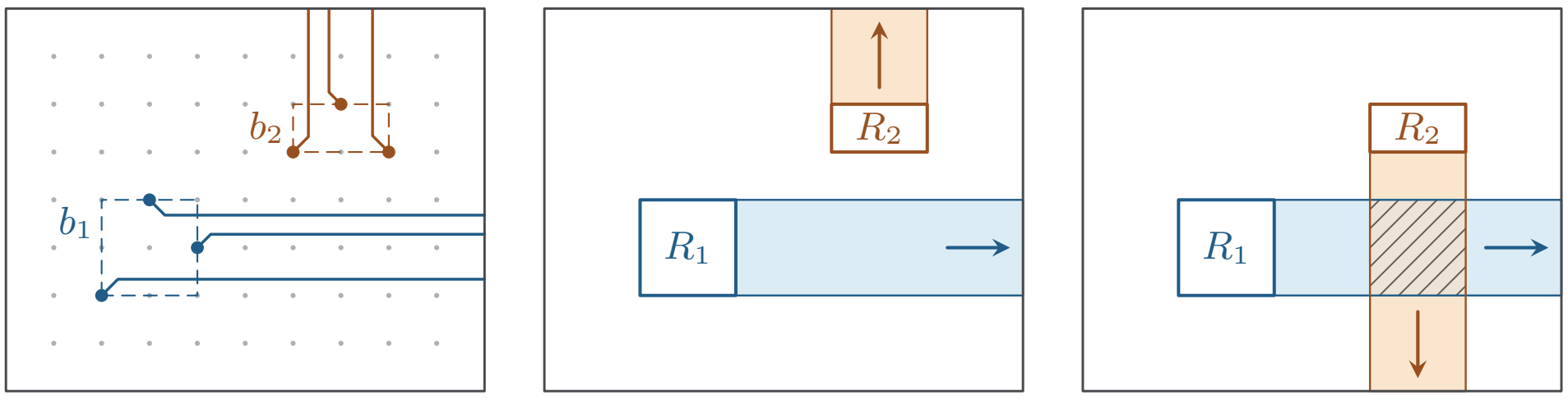

On a printed circuit board, the wires of a bus are typically routed together from a cluster of pins to the boundary of a component~\cite{WuMW13}.
The side chosen for each bus affects where it competes for space with other buses.
Ma, Kong, Wong, and Young~\cite{DBLP:conf/aspdac/MaKWY11} (see also \cite{MaWong12}) modeled this choice in \textsc{Rectangle Escape}.
In this model, the component is represented by a bounding rectangle~$\bound$ and each of the~$n$ buses by the minimum axis-parallel rectangle enclosing its pins.
Extending the rectangle of a bus to one of the four sides of~$\bound$ describes the space used to route that bus in the chosen direction~\cite{GaoDCY24}.
The goal is to choose the escape directions so as to minimize the density, that is, the maximum number of extended rectangles covering a common point.
Since buses whose routing regions overlap must use different layers in this model, the density gives a lower bound on the number of routing layers needed.
Subsequent work studied how well the minimum density can be approximated~\cite{arxiv-2309-00242} and how the complexity changes when only certain escape directions are available~\cite{AAB+26,AhmadinejadAEYZ17}.
See \cref{fig:bus-escape-model} for an example in which changing the escape direction of one bus increases the maximum density from one to two.

A very large number of routing levels might be infeasible in practice.
If connecting all buses becomes impossible with a limited number of routing layers, the next question becomes: what is the maximum number of buses that can be routed with~$d$ routing layers, where~$d$ is the maximum feasible number of routing layers.
Basu Roy, Govindarajan, Misra, and Shetty~\cite{DBLP:conf/cccg/RoyGMS14} introduced \textsc{Runaway Rectangle Escape} to study this question: given the rectangles and positive integers~$k$ and~$d$, can we extend at least~$k$ rectangles to the boundary of~$\bound$ while keeping the density at most~$d$?
Even if we leave a bus unrouted, its pins remain in place.
The model therefore still counts the bounding rectangle of these pins toward the density, but adds no extension from this rectangle to the boundary of~$\bound$.
They studied both approximation and parameterized algorithms for this problem, and Shahmohammadi, Sharif-Zadeh, and Zarrabi-Zadeh~\cite{ShahmohammadiSZ16} gave an exact algorithm for the particularly relevant case of~$d=1$.
The question of which buses can be routed together on a single layer has also motivated work on selecting pairwise disjoint rectangles that reach the boundary~\cite{DBLP:journals/tcad/AhmadinejadZ17,KongMYW10}.

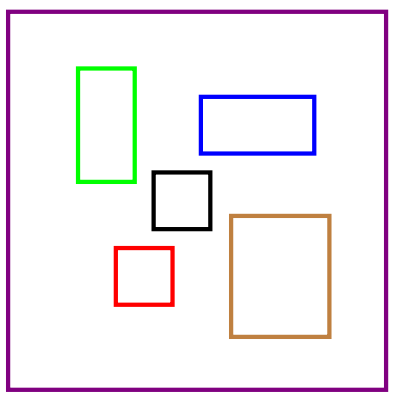
\begin{figure}
    \centering
    \begin{tikzpicture}[scale=.5,every node/.style={scale=0.5}]
        \node[rectangle,draw=violet,thick,minimum width=5cm, minimum height=5cm] at(.2,0) {};
        \node[rectangle,draw=black,thick,minimum width=.75cm, minimum height=.75cm] at(0,0) {};
        \node[rectangle,draw=green,thick,minimum width=.75cm, minimum height=1.5cm] at(-1,1) {};
        \node[rectangle,draw=red,thick,minimum width=.75cm, minimum height=.75cm] at(-.5,-1) {};
        \node[rectangle,draw=blue,thick,minimum width=1.5cm, minimum height=.75cm] at(1,1) {};
        \node[rectangle,draw=brown,thick,minimum width=1.3cm, minimum height=1.6cm] at(1.3,-1) {};
    \end{tikzpicture}
    \caption{An example instance of \textsc{Disjoint Runaway Rectangle Escape} (where the purple rectangle represents~$\bound$). The black rectangle in the middle cannot be extended if~$d=1$.}
    \label{fig:runaway-example}
\end{figure}

As an illustrative example, consider the example in \cref{fig:runaway-example}.
The four outer rectangles can be extended away from the middle without creating an intersection.
The rectangle in the middle, however, cannot be extended in any direction without intersecting one of the four outer rectangles, even if we leave that outer rectangle unextended.
Thus, if~$d=1$, the maximum number of rectangles that can be extended is four.
If all five rectangles have to be extended, then the minimum density is two.
\textsc{Rectangle Escape} and \textsc{Runaway Rectangle Escape} differ in exactly this aspect.
The former asks for the minimum density to extend all rectangles, while the latter asks for the maximum number of extendable rectangles for a fixed~$d$.

Already for~$d=2$, it is NP-hard to decide whether all rectangles can be extended~\cite{AhmadinejadAEYZ17}.
Basu Roy, Govindarajan, Misra, and Shetty~\cite{DBLP:conf/cccg/RoyGMS14} therefore considered the number~$k$ of rectangles to be extended as a parameter.
For every fixed~$d$, they gave a~$2^{O(k\log k)}n^{O(1)}$-time algorithm under the assumption that the \emph{input density}, that is, the density before any rectangle is extended, is at most~$d-1$.
This assumption guarantees that any one rectangle can be extended in any direction if the other rectangles are left in place, since a single extension increases the density at each point by at most one.
If the input already contains points of density~$d$, then even a single rectangle may be blocked in all four directions (as shown in the example in \cref{fig:runaway-example}).
Basu Roy, Govindarajan, Misra, and Shetty left open whether \textsc{Runaway Rectangle Escape} remains fixed-parameter tractable with respect to~$k$ for every fixed~$d$ in this case.
We answer this question in the affirmative.

\begin{restatable}{theorem}{mainfpt}
    \label{thm:fpt}
    \dRRE{} can be solved in $(d+1)^{O(d^2k^8)} n^{O(d)}d\log (d+1)$ time.
\end{restatable}

To coordinate horizontal and vertical extensions, we divide~$\bound$ into a grid whose number of cells is bounded in terms of~$k$ and~$d$.
In each cell where the two types of extensions can meet, we guess how much each type may contribute to the density, which allows us to compute the remaining horizontal and vertical extensions by separate dynamic programs based on a sweep-line approach.

We next consider what happens when~$d$ is no longer a constant but part of the input.
We show that we may assume that~$d<k$ as otherwise, extending the~$k$ rectangles with the lowest bottom sides downwards gives a solution (assuming~$k \leq n$ and that the input density is at most~$d$).
Substituting this bound for~$d$ in the analysis of Basu Roy, Govindarajan, Misra, and Shetty~\cite{DBLP:conf/cccg/RoyGMS14} gives a running time of~$2^{O(k\log k)}n^{O(1)}$ whenever the input density is at most~$d-1$.
If the input density is~$d$, however, we show that the problem is W[1]-hard even for the combined parameter~$k+d$.

\begin{restatable}{theorem}{mainhardness}
    \label{thm:hardness}
	\textsc{Runaway Rectangle Escape} is W[1]-hard with respect to $k+d$.
\end{restatable}

Note that the reduction necessarily requires input density~$d$.
Our hardness also holds when every chosen rectangle must be extended downwards.
We summarize our results in~\cref{tab:runaway-parameters}.

\begin{table}[tb]
    \centering
    \caption{Parameterized complexity of \textsc{Runaway Rectangle Escape}.}
    \label{tab:runaway-parameters}
    \begin{tabular}{l|cc}
         & Input density $d$ & $\leq d-1$\\
        \hline
        $d$ constant & FPT for~$k$ (\cref{thm:fpt}) & FPT for~$k$~\cite{DBLP:conf/cccg/RoyGMS14} \\
        $d$ part of the input & W[1]-hard for~$k+d$ (\cref{thm:hardness}) & FPT for~$k$ (\cref{obs:ineq_dkn} \& \cite{DBLP:conf/cccg/RoyGMS14})
    \end{tabular}
\end{table}

We finally consider \textsc{Disjoint Runaway Rectangle Escape}, that is, the case~$d=1$.
When all rectangles must be extended, this case can be solved in~$O(n\log n)$ time~\cite{AAB+26}.
For arbitrary~$k$, Shahmohammadi, Sharif-Zadeh, and Zarrabi-Zadeh~\cite{ShahmohammadiSZ16} gave an~$O(n^2\log^3 n\log\log n)$-time algorithm.
We improve this to~$o(n^2)$.

\begin{restatable}{theorem}{disjoint}
    \label{thm:disjoint}
    \textsc{Disjoint Runaway Rectangle Escape} can be solved in~$O(\frac{n^2 \poly(\log \log n)}{\log^2 n})$ time.
\end{restatable}

To obtain the algorithm, we first replace each rectangle by a point equipped with the directions in which that rectangle can be extended without intersecting another input rectangle.
We then represent partial solutions of this problem by modeling them again as a set of rectangles (which are not extended).
To determine which partial solutions to combine, we consider possible structures of solutions and add several representations of partial solutions into a set of 4-dimensional hyperrectangles that represent the union of partial solutions for certain subproblems.
Finally, we use an algorithm by Chan~\cite{Chan13} for finding a point of maximum density in this set of four-dimensional hyperrectangles.

As a byproduct of our work, we also get an~$o(n^2)$-time algorithm for the problem of extending a maximum set of points in axis-parallel directions without intersection.
The related question of connecting all prescribed points arose in the study of fault-tolerant processor arrays~\cite{BirkL92}.
Bruck and Roychowdhury~\cite{BruckR91} gave an~$O(n^3)$-time algorithm for the optimization version we study.
Palios~\cite{Palios97} improved the running time to~$O(n^2\log n)$ and asked whether it could be improved further.
Both works assume that a segment may pass through an unselected point.
We present an~$O(\frac{n^2 \poly(\log \log n)}{\log^2 n})$-time algorithm for this problem, thereby resolving an open question that stood for almost 30 years.

\section{Preliminaries}

We follow the notation of Agrawal, Ashok, Bentert, Jana, Sahu, Saurabh, and Singanporia~\cite{AAB+26}.
For a positive integer~$x$, let~$[x]=\{1,\ldots,x\}$.
Let~$\calB=[0,w)\times[0,h)$ be the bounding rectangle and let~$\calS=\{R_1,\ldots,R_n\}$ be a multiset of axis-parallel rectangles fully contained in~$\calB$.
We denote by~$x_i^\ell,x_i^r$ the left and right border coordinates of~$R_i$ and by~$y_i^b,y_i^t$ its bottom and top border coordinates.
That is, $R_i = [x_i^\ell,x_i^r) \times [y_i^b,y_i^t)$.
We assume that~$x_i^\ell < x_i^r$ and~$y_i^b < y_i^t$ for all~$i \in [n]$, that is, all input rectangles have positive width and height.

Extending a rectangle~$R$ in a direction~$\delta \in \{\downarrow,\leftarrow,\uparrow,\rightarrow\}$ replaces the coordinate of the corresponding side by the corresponding coordinate of~$\calB$ and we denote the extended rectangle by $R^\delta$.
For example, the downward extension of~$R$ is~$R^\downarrow=[x_R^{\ell},x_R^{r})\times[0,y_R^{t})$.
We denote by~$\add R\delta=R^\delta\setminus R$ the \emph{added region} of the extension.
The \emph{density} of a family of rectangles is the maximum number of its members containing a common point.
We call a direction~$\delta$ \emph{legal} for~$R$ if extending only~$R$ in direction~$\delta$ preserves density at most~$d$.
The problem we study in this paper is then defined as follows.

\defproblem{\textsc{Runaway Rectangle Escape}}{An axis-parallel rectangle~$\bound$, a multiset~$\mathcal{S}$ of~$n$ axis-parallel rectangles fully contained in~$\bound$, and two positive integers~$d$ and~$k$.}{Can we select~$k$ rectangles in~$\mathcal{S}$ and extend each of them in one of the four axis-parallel direction to the boundary of~$\bound$ such that no point is covered by more than~$d$ rectangles?}

Following the notation for direction restrictions in~\cite{AAB+26}, we write~\dDRRE, \dULRRE, \dUDRRE, and \dULDRRE{} for the variants where rectangles are only allowed to be extended to one, two adjacent, two opposite, or three directions, respectively.

\section{An FPT algorithm for constant density}
\label{sec:fpt}

We prove~\cref{thm:fpt} for instances where input density may equal~$d$ proving the problem to be fixed-parameter tractable with respect to~$k$ for every constant~$d$.
First, we present the general idea.
We check for each input rectangle in which directions it can be extended without creating a point of density greater than~$d$.
If sufficiently many rectangles with a legal vertical
direction have disjoint horizontal projections, then they can be
extended simultaneously, and the instance is solved. 
Otherwise, fewer than~$k$ vertical lines
'stab' all these rectangles. The same holds for horizontal extensions.
These stabbing lines form a grid with fewer than $k^2$ intersection points.
We add some helping lines to get a larger grid, whose number of grid points is still bounded by a function in~$k$.
We then show that only a bounded number of input rectangles contain a grid point and we guess their extension directions. 
We then solve the two problems of extending the remaining rectangles only horizontally and only vertically independently with a dynamic program. 
To handle the intersections between the two groups of extensions, we add further lines through extreme sides of some rectangles to obtain an even larger grid. 
Then, for each cell of the new grid, we guess the density that is created inside of it by vertical and horizontal extensions. 
By aligning the vertical and horizontal choices with these guesses, we resolve any conflicts between the two problems.

\subsection{Pre-processing}\label{sbsct:pre_processing}
First, consider the following observation that will be useful several times in the algorithm.

\begin{restatable}{observation}{containment}
    \label{lem:containment}
Let~$(\calB, \calS=\{R_1,\ldots,R_n\}, d, k)$ be an instance, let~$R_i,R_j\in\calS$ and let~$\delta$ be a direction such that
$\add {R_i}{\delta}\subseteq\add {R_j}{\delta}$. If~$\delta$ is legal for~$R_j$,
then~$\delta$ is legal for~$R_i$.
\end{restatable}

\begin{proof}
Every point in~$\add {R_j}{\delta}$ has original density at most~$d-1$.
As $\add {R_i}{\delta}$ is a subset of $\add {R_j}{\delta}$, this also holds for every point in~$\add {R_i}{\delta}$. Hence, extending~$R_i$
in direction~$\delta$ preserves density at most~$d$.
\end{proof}

Now, we start to describe the algorithm.
Let an input instance $(\calB, \calS=\{R_1,\ldots,R_n\}, d, k)$ be given.
If $k>n$, then we return ``no'', as it is impossible to extend more than $n$ rectangles.
Next, we compute the density of the input, which can be done in $O(n\log n)$ time using the algorithm by Alt and Scharf~\cite{AltScharf2010}.
If the input density already exceeds $d$, we return ``no''.
We remark that we can also iteratively use this algorithm after extending a single rectangle to compute all legal directions for all rectangles in polynomial time $O(n^2 \log n)$.

If~$k\le d$, we return ``yes'', as we can extend the~$k$ rectangles with smallest bottom coordinates downwards. 
This does not create any point of density $>d$, as any point whose density has increased can not be contained in any other rectangle than those $k$ rectangles.

\begin{observation}\label{obs:ineq_dkn}
    For a given instance~$(\calB, \calS, d, k)$ of \RRE, $d<k\leq n$ holds or this is a trivial instance.
\end{observation}

We now define a grid such that all potentially \emph{complicated} rectangles, those rectangles that have both a legal horizontal and a legal vertical direction, include a crossing in it. We argue that for any given input, we can find such a grid or solve the problem immediately. 

We obtain all legal directions as described above and, initiating with $X_0 = \emptyset$, sweep $\calB$ from left to right. Assume we encounter the right boundary of some rectangle $R_i$ with a legal vertical direction and that has empty intersection with all lines in $X_0$. We then add a new line $\ell_{R_i}$ to $X_0$ halfway between $x_i^r$ and the next (left or right) boundary of any rectangle to the left of $x_i^r$. We now observe the following.

\begin{restatable}{observation}{stabbing}
    \label{obs:stabbing_line_extension}
    For any two lines $\ell_{R}, \ell_{R'} \in X_0$ and rectangles $R, R'$ which forced their inclusions into $X_0$, $R$ and $R'$ can be extended simultaneously without exceeding density~$d$.    
\end{restatable}
\begin{proof}
    Assume without loss of generality that $\ell_{R}$ lies to the left of $\ell_{R'}$. Then, the leftmost boundary of $R'$ must coincide with the rightmost boundary of $R$ or lie to the right of it. Thus their horizontal projections are disjoint and hence so are their vertical extensions.
\end{proof}

\begin{figure}[t]
    \centering
    \begin{tikzpicture}
    \draw[thick] (-0.5,-0.5) rectangle (8.5,3.5);

    \draw[thick] (0,0) rectangle (8,1);
    \node at (4,0.5) {$R_0$};
    \draw[-{Stealth}, thick] (4,0.2) -- (4,-0.5);
    \draw[-{Stealth}, thick] (0.2,0.5) -- (-0.5,0.5);
    \draw[-{Stealth}, thick] (7.8,0.5) -- (8.5,0.5);

    \draw[thick] (1,1.5) rectangle (2.5,2.5);
    \node at (1.75,2) {$R_1$};
    \draw[-{Stealth}, thick] (1.75,2.3) -- (1.75,3);
    \draw[-{Stealth}, thick] (1.2,2) -- (0.5,2);

    \draw[thick] (3.25,2) rectangle (4.75,3);
    \node at (4,2.25) {$R_2$};
    \draw[-{Stealth}, thick] (4,2.8) -- (4,3.5);

    \draw[thick] (5.5,1.5) rectangle (7,2.5);
    \node at (6.25,1.75) {$R_3$};
    \draw[-{Stealth}, thick] (6.25,2.3) -- (6.25,3);
    \draw[-{Stealth}, thick] (6.8,2) -- (7.5,2);

    \draw[thick, color=red] (2.4,-0.5) -- (2.4,3.5);
    \node[red, above] at (2.4,3.5) {$v_1$};

    \draw[thick, color=red] (4.65,-0.5) -- (4.65,3.5);
    \node[red, above] at (4.65,3.5) {$v_2$};

    \draw[thick, color=red] (6.9,-0.5) -- (6.9,3.5);
    \node[red, above] at (6.9,3.5) {$v_3$};

    \draw[thick, color=blue] (-0.5,1.6) -- (8.5,1.6);
    \node[blue, left] at (-0.5,1.6) {$h_2$};

    \draw[thick, color=blue] (-0.5,0.1) -- (8.5,0.1);
    \node[blue, left] at (-0.5,0.1) {$h_1$};

\end{tikzpicture}
    \caption{An example for three vertical and two horizontal stabbing lines for an instance with $d=1$. For each rectangle $R_i$, its legal directions are indicated by arrows. }
    \label{fig:stabbing_lines}
\end{figure}
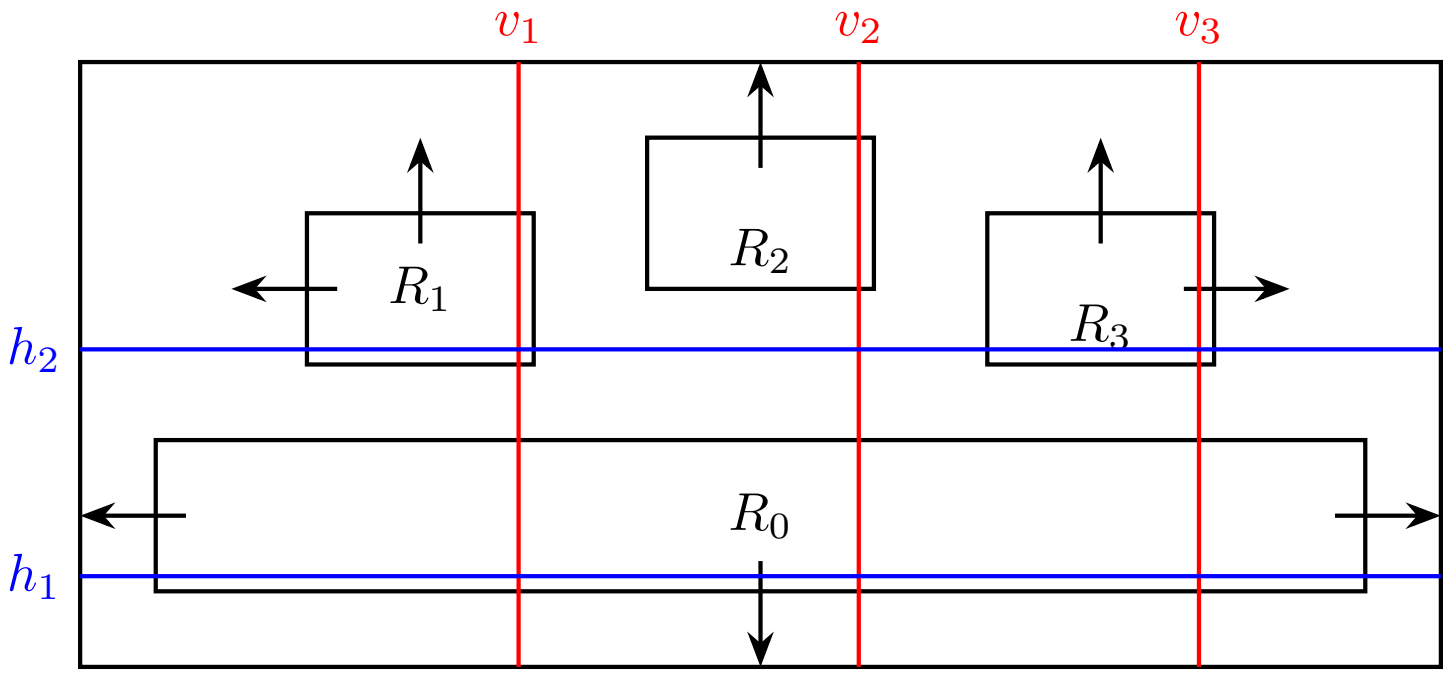

It follows that there are at least $|X_0|$ many rectangles in $\calS$ that can be extended vertically at the same time. If $k \leq |X_0|$ holds, the instance therefore is a trivial ``yes''-instance. The same clearly works for horizontal directions and we get an analogue set of at most $k-1$ horizontal stabbing lines $Y_0$ (unless we have a trivial ``yes''-instance). As an example for two sets $X_0$ and $Y_0$, consider \cref{fig:stabbing_lines}. Hence, we will always assume $|X_0|,|Y_0|\leq k$.

The lines in $X_0$ and $Y_0$ will be referred to as vertical and horizontal \emph{stabbing lines} and the grid formed by their union provides an intuitive way of partitioning the rectangles in $\calS$ into four parts. First, let~$\calC_0$ be the set of rectangles that each contain a point in~$X_0\times Y_0$. Every rectangle that has both a legal vertical and a legal horizontal direction is contained in~$\calC_0$. Next, let~$\calV_0$ be the set of rectangles with a legal vertical direction that are not contained in $\calC_0$ and let~$\calH_0$ be the analogue for the horizontal directions. 
Lastly, let~$\calO$ be the set of remaining rectangles, completing a partition of $\calS$. We will call such rectangles \emph{obstructions} since they have no legal directions. 

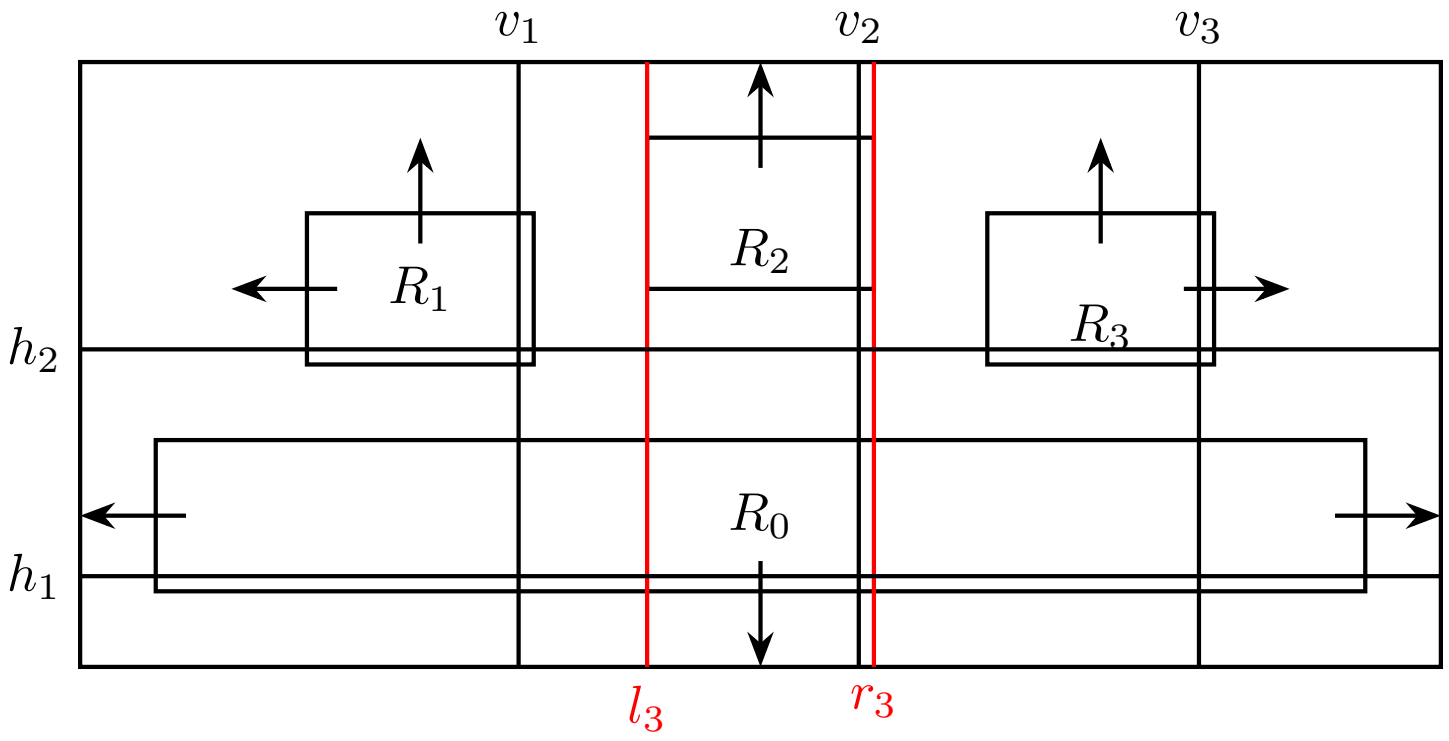
\begin{figure}[t]
    \centering
    \begin{tikzpicture}
    \draw[thick] (-0.5,-0.5) rectangle (8.5,3.5);

    \draw[thick] (0,0) rectangle (8,1);
    \node at (4,0.5) {$R_0$};
    \draw[-{Stealth}, thick] (4,0.2) -- (4,-0.5);
    \draw[-{Stealth}, thick] (0.2,0.5) -- (-0.5,0.5);
    \draw[-{Stealth}, thick] (7.8,0.5) -- (8.5,0.5);

    \draw[thick] (1,1.5) rectangle (2.5,2.5);
    \node at (1.75,2) {$R_1$};
    \draw[-{Stealth}, thick] (1.75,2.3) -- (1.75,3);
    \draw[-{Stealth}, thick] (1.2,2) -- (0.5,2);

    \draw[thick] (3.25,2) rectangle (4.75,3);
    \node at (4,2.25) {$R_2$};
    \draw[-{Stealth}, thick] (4,2.8) -- (4,3.5);

    \draw[thick] (5.5,1.5) rectangle (7,2.5);
    \node at (6.25,1.75) {$R_3$};
    \draw[-{Stealth}, thick] (6.25,2.3) -- (6.25,3);
    \draw[-{Stealth}, thick] (6.8,2) -- (7.5,2);

    \draw[thick] (2.4,-0.5) -- (2.4,3.5);
    \node[above] at (2.4,3.5) {$v_1$};
    \draw[thick] (4.65,-0.5) -- (4.65,3.5);
    \node[above] at (4.65,3.5) {$v_2$};
    \draw[thick] (6.9,-0.5) -- (6.9,3.5);
    \node[above] at (6.9,3.5) {$v_3$};

    \draw[thick, color=red] (3.25,-0.5) -- (3.25,3.5);
    \node[red,below] at (3.25,-0.5) {$l_3$};
    \draw[thick, color=red] (4.75,-0.5) -- (4.75,3.5);
    \node[red,below] at (4.75,-0.5) {$r_3$};

    \draw[thick] (-0.5,1.6) -- (8.5,1.6);
    \node[left] at (-0.5,1.6) {$h_2$};
    \draw[thick] (-0.5,0.1) -- (8.5,0.1);
    \node[left] at (-0.5,0.1) {$h_1$};

\end{tikzpicture}
    \caption{The example from \cref{fig:stabbing_lines}, after all helping lines were added for $v_2$ in the upwards direction. Only $l_3$ and $r_3$ are shown, since all of $l_1,l_2,r_1,r_2$ coincide with $v_2$.}
    \label{fig:helping_lines}
\end{figure}

It follows that rectangles from $\calH_0$ must lie entirely between two vertical stabbing lines or a single vertical stabbing line and the boundary. Similarly, the analogue holds for each rectangle in $\calV_0$ and containment between horizontal stabbing lines. Assign each of the rectangles in $\calH_0$ or $\calV_0$ to the vertical (or horizontal) strip in which they lie and call it their \emph{stabbing column} (or \emph{stabbing row}). 
Each rectangle $R \in \calH_0 \cup \calV_0$ now has a stabbing line associated with it and a rough location consisting of a stabbing column or row. 
As a last step of this construction, we introduce sets of \emph{helping lines}. Let $L \in X_0$ be some vertical stabbing line and let $U_L$ be the set of all rectangles $R \in \calV_0$ that have a legal upward direction and for which $L \cap R \neq \emptyset$ holds. For the $i$-th stabbing row, we define coordinates $l_i$ and $r_i$ as follows, where, $h_i \in Y_0$ refers to the $i$-th horizontal line from the bottom.
\begin{equation}
    l_i := \begin{cases}
    \min (\{x_j^\ell \mid R_j \in U_L, y_j^t < h_i\} \cup \{L\}) & \text{, if }  1 \leq i \leq |Y_0| \\
        \min (\{x_j^\ell \mid R_j \in U_L\} \cup \{L\}) & \text{, if }  i = |Y_0| + 1\\
    \end{cases}
\end{equation}
We define~$r_i$ analogously for the rightmost boundaries underneath $h_i$.
Now, the \emph{helping lines} for the upward direction along $L$ are vertical lines at the $x-$coordinates $\{l_i\mid 1\leq i\leq |Y_0|+1\}$ and $\{r_i\mid 1\leq i\leq |Y_0|+1\}$. Consider \cref{fig:helping_lines} for an example. Define helping lines for all other combinations of directions and stabbing lines analogously. We then add all vertical lines to $X_0$ and call this new set $X$. Similarly, we denote the union of horizontal helping lines and $Y_0$ by $Y$. For each line in $X_0$, at most $k+1$ helping lines on the left and at most $k+1$ on the right are added for each direction, so we have~$|X| \leq (4k+5)|X_0| < 4k^2+5k$ and $|Y| \leq (4k+5)|Y_0| < 4k^2+5k$. 
For each point in $\calB$, at most $d$ rectangles in $\calS$ include this point, since we checked input density. Thus, there is a set $\calC$ of at most $d|X| |Y| \in O(dk^4)$ rectangles that have an intersection between some line in $X$ with a line in $Y$ within their boundary. Note that $\calC_0 \subseteq \calC$.
We then refine the horizontal and vertical rectangles into two new sets $\calH := \calH_0 \setminus \calC$ and $\calV := \calV_0 \setminus \calC$. 

\subsection{Intersections of vertical and horizontal extensions}\label{sbsct:vert_hori_intersections}

We now consider how vertical and horizontal extensions can interact.

\begin{restatable}{lemma}{orientation}
\label{lem:orientation}
Let $V\in\calV_0$ be a rectangle with legal vertical direction $\delta_1$ and let $H\in\calH_0$ be a rectangle with legal horizontal direction $\delta_2$. 
Further, let~$\add{V}{\delta_1}\cap \add{H}{\delta_2}\not=\emptyset$, let $x\in X_0$ be a vertical stabbing line that stabs $V$ and let $y\in Y_0$ be a horizontal stabbing line that stabs $H$.

If $\delta_1=\;\uparrow$ and $\delta_2=\;\leftarrow$, then~$x<x_H^{\ell}$ and~$y>y_V^{t}$.
If $\delta_1=\;\uparrow$ and $\delta_2=\;\rightarrow$, then~$x>x_H^{r}$ and~$y>y_V^{t}$.
If $\delta_1=\;\downarrow$ and $\delta_2=\;\leftarrow$, then~$x<x_H^{\ell}$ and~$y<y_V^{b}$.
If $\delta_1=\;\downarrow$ and $\delta_2=\;\rightarrow$, then~$x>x_H^{r}$ and~$y<y_V^{b}$.
\end{restatable}

\begin{proof}
Assume that $\delta_1=\;\uparrow$ and $\delta_2=\;\leftarrow$. The other cases work analogously.
Let $z$ be some point in $\add{V}{\delta_1}\cap \add{H}{\delta_2}$.
As $H\not\in \calC_0$, $H$ does not intersect any line from $X_0$, so it lies entirely on one side of $x$.
Now assume towards a contradiction that $H$ lies completely on the left of $x$, that is~$x>x_H^{r}$.
Since~$x_V^\ell\leq z_x<x_H^\ell<x_H^r<x\leq x_V^r$, the horizontal
projection of~$H$ is contained in that of~$V$. 
Moreover,
$y_H^{t}\geq z_y\geq y_V^{t}$ holds, so $\add H\uparrow\subseteq\add V\uparrow$ follows.
Then by~\cref{lem:containment}, upwards is legal for~$H$, which is a contradiction.
Hence, $H$ has to lie completely to the right of $x$, that is $x<x_H^{\ell}$.

Similarly, $V$ avoids every line of~$Y_0$ and hence lies completely on one side of $y$. 
Assume towards a contradiction that~$y<y_V^{b}$.
Then $y_H^t\geq z_y\geq y_V^t>y_V^b>y\geq y_H^b$ and $x_V^\ell\leq z_x<x_H^\ell$ lead to
$\add V\leftarrow\subseteq\add H\leftarrow$. By~\cref{lem:containment} this is a contradiction to left not being legal for~$V$.
Hence, $y>y_V^{t}$.
\end{proof}

The following lemma shows that all original rectangles intersected by the crossing between a vertical and a horizontal extension have to contain a point of the grid $X\times Y$.

\begin{restatable}{lemma}{capture}
\label{lem:capture}
Let $V\in\calV$ be a rectangle with legal vertical direction $\delta_1$ and let $H\in\calH$ be a rectangle with legal horizontal direction $\delta_2$. 
Further, let~$z$ be a point that belongs to $\add{V}{\delta_1}\cap \add{H}{\delta_2}$.
Then, every original rectangle containing~$z$
belongs to~$\calC$.
\end{restatable}

\begin{proof}
Assume without loss of generality that the extension directions of $V$ and $H$ are upwards and leftwards respectively.
Let~$R\in\calS$ be an original rectangle that contains~$z$.
We will show that $R$ meets some line in $X$ and that $R$ meets some line in $Y$. 
Then, it follows that $R$ contains some grid intersection and thus $R\in \calC$ must hold.

Assume towards a contradiction
that $R$ meets no line of~$X$. 
Then in particular, $R$ meets no vertical stabbing line and can thus have no legal vertical direction.
Let $x\in X_0$ be a vertical stabbing line that stabs $V$ and let $y\in Y_0$ be a horizontal stabbing line that stabs $H$.
As $R$ avoids all lines of $X$, it
lies entirely on one side of~$x$.
First assume that $R$ lies completely to the left of $x$.
Let $U$ be the set of all rectangles from $U_x$ whose top border is below $y$ (recall that $U_x$ is the set of all rectangles from $\calV_0$ that have a legal upward direction and for which $x\cap R\not=\emptyset$ holds).
Let $T\in \calV_0$ be the rectangle in $U$ for which the left coordinate $x_T^\ell$ was added as a helping line to $X$ in~\cref{sbsct:pre_processing}.
Note, that $T$ has to lie completely below $y$ as it is in $U$.
As $R$ avoids all lines of $X$, it
lies entirely on the right side of~$x_T^\ell$.
Now, we have $x_T^\ell<x_R^\ell<x_R^r<x\leq x_T^r$, which implies that the horizontal projection of $R$ is completely contained in that of $T$.
We make a case distinction by comparing the vertical positions of $T$ and $R$ and the cases are illustrated in~\cref{fig:fpt_algo_vert_hor_intersect}.

\textbf{Case 1: $y_T^t\leq y_R^t$.}
In this case $\add R\uparrow\subseteq\add T\uparrow$ holds, contradicting
\cref{lem:containment}.

\textbf{Case 2: $y_T^t>y_R^t$ and $y_T^b\geq y_R^t$.}
In this case, the vertical projection of $T$ is completely contained in that of $H$, because of $y_H^t\geq y\geq y_T^t>y_T^b\geq y_R^t\geq z_y\geq y_H^b$.
Furthermore, $x_T^\ell\leq x<x_H^\ell$ holds by~\cref{lem:orientation}, so $\add{T}{\leftarrow}\subseteq\add{H}{\leftarrow}$ follows. 
As $T\in\calV_0$ and hence $T$ has no legal horizontal direction, this contradicts~\cref{lem:containment}.

\textbf{Case 3: $y_T^t>y_R^t$ and $y_T^b<y_R^t$.}
In this case, as upwards is not legal for $R$, there has to be a point $p$ of density $d$ with $y_T^t>p_y\geq y_R^t$ and $x_R^\ell\leq p_x< x_R^r$.
But then, we have $p_x\leq x_R^r< x<x_H^\ell$, so $p$ lies to the left of $H$ and we have $y_H^t\geq y \geq y_T^t>p_y\geq y_R^t\geq z_y\geq y_H^b$, so the vertical projection of $p$ is contained in that of $H$. 
Then $p\in\add{H}{\leftarrow}$ follows, which contradicts left being legal for $H$.

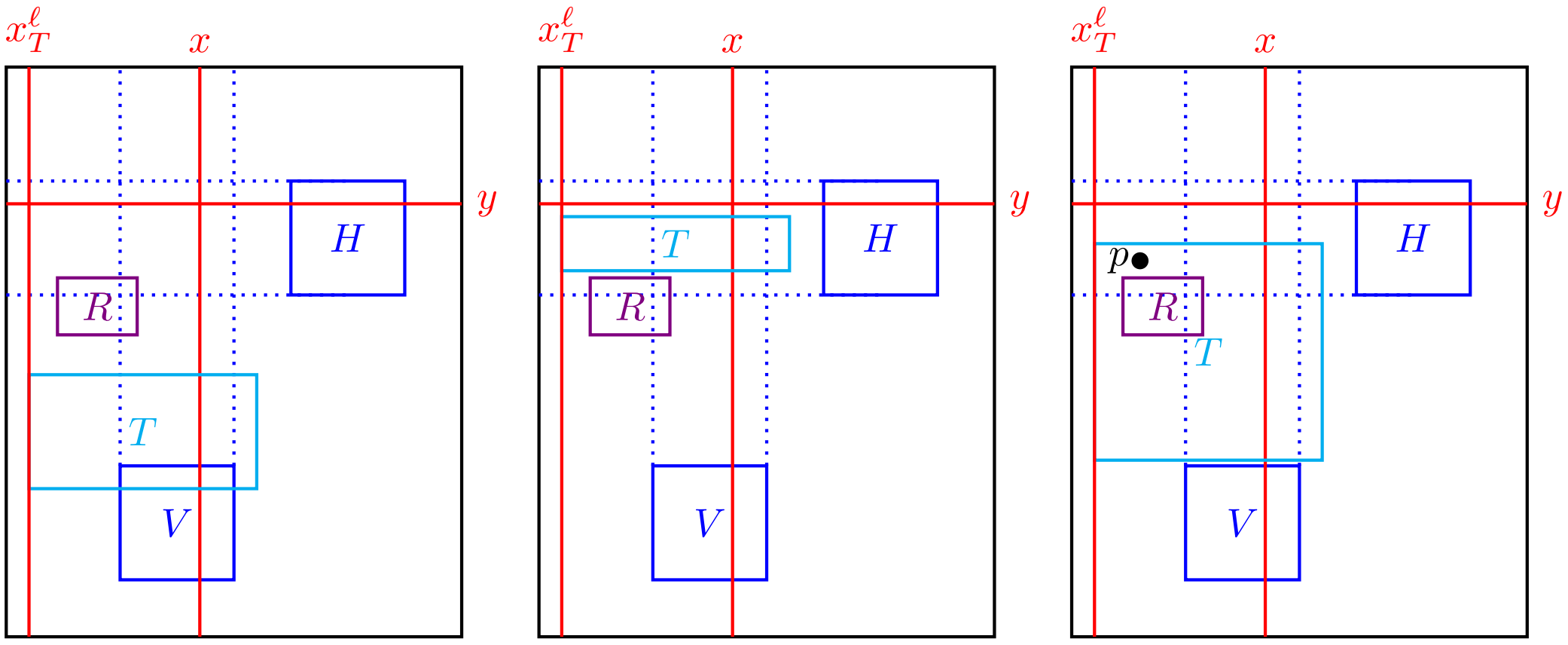
\begin{figure}
\centering
\begin{tikzpicture}
\node[rectangle,draw,thick,minimum width=4cm, minimum height=5cm] at (0,0) {};
\node[rectangle,draw=blue,thick,minimum width=1cm, minimum height=1cm] at (-0.5,-1.5) {\textcolor{blue}{$V$}};
\draw[blue,thick,dotted] (-1,-1)--(-1,2.5);
\draw[blue,thick,dotted] (0,-1)--(0,2.5);
\node[rectangle,draw=blue,thick,minimum width=1cm, minimum height=1cm] at (1,1) {\textcolor{blue}{$H$}};
\draw[blue,thick,dotted] (-2,1.5)--(1,1.5);
\draw[blue,thick,dotted] (-2,0.5)--(1,0.5);
\draw[red,thick] (-0.3,-2.5)--(-0.3,2.5) node [above] {$x$};
\draw[red,thick] (-2,1.3)--(2,1.3) node [right] {$y$};
\node[rectangle,draw=violet,thick,minimum width=0.7cm, minimum height=0.5cm] at (-1.2,0.4) {\textcolor{violet}{$R$}};
\node[rectangle,draw=cyan,thick,minimum width=2cm, minimum height=1cm] at (-0.8,-0.7) {\textcolor{cyan}{$T$}};
\draw[red,thick] (-1.8,-2.5)--(-1.8,2.5) node [above] {$x_T^\ell$};
\end{tikzpicture}
\begin{tikzpicture}
\node[rectangle,draw,thick,minimum width=4cm, minimum height=5cm] at (0,0) {};
\node[rectangle,draw=blue,thick,minimum width=1cm, minimum height=1cm] at (-0.5,-1.5) {\textcolor{blue}{$V$}};
\draw[blue,thick,dotted] (-1,-1)--(-1,2.5);
\draw[blue,thick,dotted] (0,-1)--(0,2.5);
\node[rectangle,draw=blue,thick,minimum width=1cm, minimum height=1cm] at (1,1) {\textcolor{blue}{$H$}};
\draw[blue,thick,dotted] (-2,1.5)--(1,1.5);
\draw[blue,thick,dotted] (-2,0.5)--(1,0.5);
\draw[red,thick] (-0.3,-2.5)--(-0.3,2.5) node [above] {$x$};
\draw[red,thick] (-2,1.3)--(2,1.3) node [right] {$y$};
\node[rectangle,draw=violet,thick,minimum width=0.7cm, minimum height=0.5cm] at (-1.2,0.4) {\textcolor{violet}{$R$}};
\node[rectangle,draw=cyan,thick,minimum width=2cm, minimum height=0.3cm] at (-0.8,0.95) {\textcolor{cyan}{$T$}};
\draw[red,thick] (-1.8,-2.5)--(-1.8,2.5) node [above] {$x_T^\ell$};
\end{tikzpicture}
\begin{tikzpicture}
\node[rectangle,draw,thick,minimum width=4cm, minimum height=5cm] at (0,0) {};
\node[rectangle,draw=blue,thick,minimum width=1cm, minimum height=1cm] at (-0.5,-1.5) {\textcolor{blue}{$V$}};
\draw[blue,thick,dotted] (-1,-1)--(-1,2.5);
\draw[blue,thick,dotted] (0,-1)--(0,2.5);
\node[rectangle,draw=blue,thick,minimum width=1cm, minimum height=1cm] at (1,1) {\textcolor{blue}{$H$}};
\draw[blue,thick,dotted] (-2,1.5)--(1,1.5);
\draw[blue,thick,dotted] (-2,0.5)--(1,0.5);
\draw[red,thick] (-0.3,-2.5)--(-0.3,2.5) node [above] {$x$};
\draw[red,thick] (-2,1.3)--(2,1.3) node [right] {$y$};
\node[rectangle,draw=violet,thick,minimum width=0.7cm, minimum height=0.5cm] at (-1.2,0.4) {\textcolor{violet}{$R$}};
\node[rectangle,draw=cyan,thick,minimum width=2cm, minimum height=1.9cm] at (-0.8,0) {\textcolor{cyan}{$T$}};
\draw[red,thick] (-1.8,-2.5)--(-1.8,2.5) node [above] {$x_T^\ell$};
\node (p) at (-1.4,0.8)[circle,fill,inner sep=1.5pt]{};
\node[xshift=-3pt] at (p.west){$p$};
\end{tikzpicture}
\caption{The three cases how the vertical positions of $T$ and $R$ can relate to each other. On the left, the top border of $T$ is not above the top border of $R$.
In the middle, the bottom border of $T$ is not below the top border of $R$. 
On the right, the top border of $R$ is strictly contained in $T$.
}
\label{fig:fpt_algo_vert_hor_intersect}
\end{figure}

Now assume, that instead of lying completely to the left of $x$, $R$ lies completely to the right of $x$. 
Then instead of $T$, we take the rectangle $T'$ in $U$ for which the right coordinate~$x_{T'}^r$ was added as a helping line to $X$.
As $R$ avoids all lines of $X$, it
lies entirely on the left side of~$x_{T'}^r$.
Now, we have $x_{T'}^\ell\leq x<x_R^\ell<x_R^r\leq x_{T'}^r$, which implies that the horizontal projection of $R$ is completely contained in that of $T'$.
Then, we can apply the same case distinction to obtain a contradiction in any case, with the only difference that in Case 3 it could also happen that $p$ does not lie to the left of $H$, but then it would follow that either $H$ intersects a vertical helping line or upwards is legal for $H$ which is also a contradiction.

We conclude that~$R$ intersects a line of~$X$.
The argument that $R$ intersects a line in $Y$ is analogous and therefore omitted.
Then $R$ contains the intersection of these lines,
so~$R\in \calC$.
\end{proof}

\subsection{Combining partial solutions}\label{sbsct:guessing_cells}

Now, we show how to choose extensions for different $\calC,\calV$ and $\calH$ separately and then combine the solutions.
At first we guess for each rectangle in $\calC$ how it is extended ($\leftarrow,\rightarrow,\uparrow,\downarrow$, no extension).
Let $\calC'$ be a copy of $\calC$, in which we replace every rectangle $R$ that is selected to be extended in a direction $\delta$ by $R^\delta$.
Further, set $\calS':=(\calS\setminus \calC)\cup\calC'$.
Using the algorithm by Alt and Scharf~\cite{AltScharf2010}, it is determined whether the density of $(\calB,\calS',d,k)$ is greater than $d$ and if it is, the guess is discarded.
Otherwise, let $k_\calC$ be the number of rectangles from $\calC$ that have been extended. 
Then all side coordinates of rectangles from $\calC'$ as well as the sides of $\calB$ are added as further grid lines to the grid $X\times Y$.
Denote the resulting grid by $\widehat X\times \widehat Y$.
Since $|\calC|\in O(dk^4)$ and $|X|,|Y|\in O(k^2)$, we have $|\widehat X|, |\widehat Y|\in O(dk^4)$.
We call the region $[x_1,x_2)\times[y_1,y_2)$ in $\calB$ between two consecutive vertical coordinates $x_1,x_2\in\widehat X$ and two consecutive horizontal coordinates $y_1,y_2\in \widehat Y$ a \emph{cell}.
Thus, the new grid has $O(d^2k^8)$ cells and each point in $\calB$ is contained in exactly one cell.
The following observation specifies how extensions of different rectangles can intersect a cell.

\begin{restatable}{observation}{cells}    
\label{obs:cells}
Let $Z=I\times J$ be a cell of the $\widehat X\times \widehat Y$-grid. Each rectangle from $\calC'$ either contains all of $Z$ or does not meet $Z$ at all.
Furthermore, let $z=(z_x,z_y)\in Z$ belong to
$A_{\delta_1}(V)\cap A_{\delta_2}(H)$, for $V\in\calV$ with legal direction $\delta_1$ and $H\in\calH$ with legal direction $\delta_2$.
Then $\{z_x\}\times J\subseteq A_{\delta_1}(V)$ and
$I\times\{z_y\}\subseteq A_{\delta_2}(H)$.
\end{restatable}

\begin{proof}
For each rectangle $R\in\calC'$ the lines at the coordinates of its boundary are lines of the grid, hence $R$ is the union of cells. 
This shows the first statement.

For the second statement, consider $\delta_1=\uparrow$ and
$\delta_2=\leftarrow$.
The proof for the other pairs of directions is analogous.
Let $x\in X_0$ stab $V$ and let $y\in Y_0$
stab $H$. 
By~\cref{lem:orientation}, we have $x<x_H^\ell$ and $y_V^t<y$.
Among the rectangles in $\mathcal V_0$ stabbed by $x$ with a legal
upward direction and top border below $y$, let $T$ be the one with the largest right boundary coordinate.
Then $x_T^r$ was added as a helping line in~\cref{sbsct:pre_processing}.
If $x_H^r\le x_T^r$, then
$x_T^\ell\le x<x_H^\ell$ and $y_T^t<y<y_H^t$ imply
$A_\uparrow(H)\subseteq A_\uparrow(T)$. 
By~\cref{lem:containment}, upwards
would be legal for $H$, contradicting $H\in\mathcal H_0$.
Moreover, $H$ avoids the line at $x_T^r$, since otherwise it would contain a grid intersection point.
Hence $x_V^r\le x_T^r<x_H^\ell$.

Similarly, among the rectangles in $\mathcal H_0$ stabbed by $y$
with a legal leftward direction and left border to the right of $x$,
let $W$ be the one with the smallest bottom boundary coordinate. 
Then $y_W^b$ was added as a helping line in~\cref{sbsct:pre_processing}. 
If $y_V^b\ge y_W^b$, then $A_\leftarrow(V)\subseteq A_\leftarrow(W)$,
so leftwards would be legal for $V$ by~\cref{lem:containment}. 
Since $V$
also can not contain the grid intersection at $(x,y_W^b)$, we
obtain $y_V^t\le y_W^b\le y_H^b$.

Now $z_x<x_V^r\le x_T^r$ and $z_y\ge y_H^b\ge y_W^b$. 
Since $x_T^r$ and $y_W^b$
are grid coordinates, every coordinate in $I$ is less than $x_T^r$ and
every coordinate in $J$ is at least $y_W^b$. 
Thus,
$\{z_x\}\times J\subseteq A_\uparrow(V)$ and
$I\times\{z_y\}\subseteq A_\leftarrow(H)$, as claimed.
\end{proof}

For each cell $Z$ let $s_\calC^Z$ be the number of rectangles from $\calC'$ that contain $Z$.
Next, two numbers $s_\calV^Z, s_\calH^Z\in\{0,\ldots,d\}$ are guessed such that $s_\calC^Z+s_\calV^Z+s_\calH^Z\leq d$ is satisfied.
For a cell $Z=I\times J$, the \emph{vertical bound} $s_\calV^Z$ is respected if, for every
$x\in I$, at most $s_\calV^Z$ selected vertical added regions contain
$\{x\}\times J$. The horizontal bound is defined analogously, using
$I\times\{y\}$ for every $y\in J$.
Lastly, two independent optimization problems are solved, which are described in~\cref{sbsct:dynamic_program}.
The vertical problem chooses rectangles from~$\calV$
to extend so that the combined density of rectangles from $S'$ after these extensions is at most $d$ and each vertical bound $s_\calV^Z$ is respected.
We apply~\cref{lem:up_dynprog} to the instance $(\calB,\calS',d,k)$ with $\calC'$ as the set of obstructions.
The horizontal problem is symmetric, requiring that each horizontal bound $s_\calH^Z$ is respected. 
Let~$k_\calV$ and~$k_\calH$ be the respective optima.
The following lemma shows that we can combine the vertical and horizontal solutions provided by the dynamic programs to obtain a solution for the original instance.

\begin{restatable}{lemma}{combining}
\label{lem:combining_solutions}
If the vertical dynamic program returns $k_\calV$ rectangles that can be extended and the horizontal dynamic program returns $k_\calH$ rectangles that can be extended, then in the original instance $k_\calC+k_\calV+k_\calH$ rectangles can be extended without creating a point of density greater than $d$.
Furthermore, if the original instance has a solution extending $k_\calC$ rectangles from $\calC$, $k_\calV$ rectangles from $\calV$ and $k_\calH$ rectangles from $\calH$, then there is a guess for which the two dynamic programs find solutions of size at least $k_\calV$ and $k_\calH$ respectively.
\end{restatable}

\begin{proof}
To show the first statement, assume that \dUDRRE{} on the instance $(\calB,\calS',d,k)$ returns $k_\calV$ rectangles and \dLRRRE{} on the instance $(\calB,\calS',d,k)$ returns $k_\calH$ rectangles.
Then, the rectangles that \dUDRRE{} chose to extend are all contained in $\calV$, as rectangles from $\calC'$ are not allowed to be extended in this problem and rectangles from $\calH$ do not have a legal vertical direction. 
Similarly, the rectangles that \dLRRRE{} chose to extend are all contained in $\calH$.
We show that in the original instance these $k_\calV$ rectangles from $\calV$ and $k_\calH$ rectangles from $\calH$ as well as the $k_\calC$ rectangles from $\calC$ that were guessed to be extended, can all be extended simultaneously without creating a point of density greater than $d$.
If a point \(z\) is covered by selected added regions of at most one orientation, its density is at most \(d\) by the corresponding directional dynamic program. Otherwise, let \(Z\) be the cell containing \(z\). By \cref{lem:capture}, every original rectangle containing \(z\) belongs to \(\mathcal C\), so the density of \(\mathcal S'\) at \(z\) is \(s_C^Z\).
By~\cref{obs:cells}, every vertical added region containing $z$ is counted
in the vertical bound at $z_x$, and every horizontal added region
containing $z$ is counted in the horizontal bound at $z_y$.
As the dynamic programs check that the vertical/horizontal bound is respected, the density at $z$ is at most $s_\calC^Z+s_\calV^Z+s_\calH^Z$.
It follows that $k_\calC+k_\calV+k_\calH$ rectangles can be extended in the original instance.

To show the second statement, assume that the original instance has a solution extending $k$ rectangles of which $k_\calC$ are from $\calC$, $k_\calV$ are from $\calV$ and $k_\calH$ are from $\calH$.
Use the choices of this solution for $\mathcal C$. 
For each cell
$Z=I\times J$, choose $s_\calV^Z$ as the maximum number of selected
vertical added regions containing $\{x\}\times J$ over all $x\in I$,
and choose $s_\calH^Z$ analogously. 
Let $x^Z$ and $y^Z$ be vertical and horizontal coordinates respectively attaining these maxima.
Then every added region counted by either maximum contains the point $(x^Z,y^Z)$, as do all rectangles counted by $s_\calC^Z$.
Hence $s_\calC^Z+s_\calV^Z+s_\calH^Z$ is at most $d$, so these guesses are allowed.
Furthermore, the density can only decrease when either rectangles from $\calH$ or from $\calV$ are not extended. 
Therefore, the two dynamic programs can find the solutions that correspond to the original solution restricted to rectangles from $\calV$ or $\calH$ respectively.
\end{proof}

The algorithm returns ``yes'' if $k_\calC+k_\calV+k_\calH\ge k$ for some guess.
If no guesses lead to this inequality, the algorithm returns ``no''.

\subsection{The directional dynamic program}\label{sbsct:dynamic_program}

As the last remaining ingredient in the algorithm, we now supply a dynamic program to solve an optimization variant of \dUDRRE{}, where a given subset $\calO$ of the rectangles may not be extended and we are additionally given a list $\mathcal{Z}$ of cells with associated vertical bounds~$s_\calV^Z$ that need to be respected.
As in a similar algorithm by Agrawal, Ashok, Bentert, Jana, Sahu, Saurabh, and Singanporia~\cite{AAB+26}, the directional dynamic program sweeps from left to right. 
At each step it records which active rectangles are extended upwards and which are extended downwards, at most $d$ in each direction.
We then maximize over the number of extended rectangles among the rectangles introduced so far, subject to all the above restrictions. After proving the following \cref{lem:up_dynprog}, we can then combine it with~\cref{lem:combining_solutions} to prove~\cref{thm:fpt}.

\begin{restatable}{lemma}{updynprog}
\label{lem:up_dynprog}
    Given a set $\calO \subseteq \calS$ and non-empty set of cells $\mathcal{Z}$ with associated values $s_\calV^Z$ for each $Z \in \mathcal{Z}$, the optimization variant of \dUDRRE{} can be solved in~$|\mathcal{Z}|n^{O(d)}$ time. In the returned solution, no rectangles from $\calO$ are extended and for each cell~$Z \in \mathcal{Z}$, its vertical bound~$s_\calV^Z$ is respected.
\end{restatable}

\begin{proof} 
Let~$(\calB,\calS,d,k)$ be an instance of \dUDRRE{}, let~$p_0$ be the left boundary of~$\calB$ and let~$p_1, \dots, p_{2n}$ be a non-decreasing ordering of the coordinates of the left and right borders of all the rectangles in~$\calS$, where right borders precede left borders and all other ties are broken arbitrarily, however we also store a list $R_1, \dots, R_{2n}$ of rectangles associated with this ordering (each rectangle appears exactly twice). For~$i \in \{0, \dots, 2n\}$, let~$\calS_i \subseteq \calS$ be the set of rectangles appear at least once in $R_1, \dots, R_{2n}$ before or at the $i-$th entry and let~$A_i \subseteq \calS_i$ be the set of \emph{active} rectangles, i.e. those rectangles that appear exactly once in this prefix. 
We describe a dynamic program that operates with a sweep-line. For a sweep-line position~$i \in \{0, \dots, 2n\}$ and two disjoint sets~$U,D \subseteq A_i \setminus\calO$ of active, non-obstruction rectangles, such that~$|U|, |D| \leq d$, the table entry~$T[i, U, D]$ will store the maximum amount of rectangles in~$\calS_i$ that can be extended such that among rectangles in~$A_i$, precisely those in~$U$ are extended upwards, exactly those in in~$D$ are extended downwards, for each cell~$Z \in \mathcal{Z}$, the vertical boundary~$s_\calV^Z$ is respected, and no point of density exceeding~$d$ is created in~$\calS_i$. Specifically, this implies that no rectangle in~$A_i \setminus(U \cup D)$ is extended and we also demand that~$\calO \cap (U \cup D) = \emptyset$. If no such configuration exists, then we set the entry to be~$-\infty$.
We now describe the recursive definition of these entries, beginning with~$T[0, \emptyset, \emptyset] = 0$.
For~$i > 0$, we then distinguish between two cases. First assume that at time $i$, $R_i$ is encountered for the first time, i.e.~$p_i$ is its leftmost boundary. If extending the rectangles in~$U$ upwards and the rectangles in~$D$ downwards at the same time while leaving all other rectangles in $S_i$ unextended causes density on $p_i$ to exceed~$d$, we set~$T[i, U, D] = - \infty$. Similarly, if this combined extension would violate~$s_\calV^Z$ for some cell $Z \in \mathcal{Z}$, we also set~$T[i, U, D] = - \infty$. Otherwise, if~$R_i \in U$, then we define~$T[i, U, D] = T[i-1, U \setminus\{R_i\}, D] + 1$ and similarly, if~$R_i \in D$, we define~$T[i, U, D] = T[i-1, U, D\setminus\{R_i\}] + 1$. Finally, if~$R_i \notin U \cup D$, we simply set~$T[i, U, D] = T[i-1, U, D]$.

If~$i$ marks the second appearance of~$R_i$ and~$p_i$ is its rightmost boundary, then set~$T[i, U, D] = \max\{T[i-1, U\cup\{R_i\}, D], T[i-1, U, D\cup\{R_i\}], T[i-1, U, D]\}$.

The algorithm concludes after all entries~$T[2n, U, D]$ are successfully calculated by returning their maximum value.

We now use induction to prove that this algorithm functions correctly. The initial value of~$T[0, \emptyset, \emptyset] = 0$ is correct as there can be neither extensions nor overlap in~$\calS_0$. Now assume that all entries~$T[i', U, D]$ are computed correctly for all~$0 \leq i' < i$. Let~$R_i$ be a rectangle that is encountered for the first time. If~$R_i \notin U\cup D$ and extending all rectangles in $U$ upwards and all rectangles in $D$ downwards complies with the maximum density $d$ and all vertical bounds, then a witness of~$T[i-1, U, D]$ is also a witness for~$T[i, U, D]$ if we add~$R_i$ to the set of rectangles but don't extend it. Thus, we can set~$T[i, U, D] = T[i-1, U, D]$ as desired. 
Now consider the case where~$p_i$ marks the left boundary of some rectangle~$R_i \in U$ (the case where~$R_i \in D$ is handled analogously). If there is no allowed configuration where all rectangles in~$U$ are extended upwards and all rectangles in~$D$ are extended downwards, then we assign~$-\infty$ as desired. Otherwise, extending all rectangles in~$U$ upwards and all rectangles in~$D$ downwards does not create a point of density larger than~$d$ on~$p_i$ and all values$s_\calV^Z$ for cells are respected. We may now take any combination of extensions witnessed by~$T[i-1, U \setminus\{R_i\}, D]$ and add an upwards extension for~$R_i$ to it. This can only increase density in or above $R_i$. Also, since the only vertical extensions that could possibly intersect with $R_i^\uparrow$ must also be active in $A_i$, checking for violations of any~$s_\calV^Z$ among the extensions in $U$ and $D$ is sufficient. Thus, the values~$s_\calV^Z$ are respected everywhere and setting~$T[i, U, D] = T[i-1, U \setminus\{R_i\}, D] + 1$ is correct. 
If $i$ marks $p_i$ being the rightmost boundary of~$R_i$, then this rectangle is no longer active, i.e.~$R_i \notin A_i$. Since it was active for the previous location of the sweep, we need to consider the three different cases in how~$R_i$ was involved in a previous setup. Since~$R_i$ is either extended upwards, downwards or not at all, we check the corresponding table entries,~$T[i-1, U\cup\{R_i\}, D], T[i-1, U, D\cup\{R_i\}]$ and~$T[i-1, U, D]$, respectively. Since we only store the maximum number of simultaneously extended rectangles, taking the maximum among these solutions is sufficient. 

For the running time, first count the number of table entries. For each~$i \in [2n]$, there are at most~$n^{O(d)}$ entries, since both~$|U| \leq d$ and~$|D| \leq d$. 
Computing each entry can be done in time~$O(|\mathcal{Z}|d \log (d+1) + n \log n)$. Extending all rectangles in~$U$ upwards, all rectangles in~$D$ downwards and then computing the maximum density along~$p_i$ can be done via the algorithm by Alt and Scharf~\cite{AltScharf2010} in time~$n \log n$. Checking for violations on any $s_\calV^Z$ after these extensions can then be done in time~$d \log (d+1)$ for each cell. Thus, the total running time is in~$|\mathcal{Z}|n^{O(d)}d\log (d+1)$.
\end{proof}

We are now in a position to prove \cref{thm:fpt}.

\mainfpt*

\begin{proof}
First we show that the algorithm from the previous subsections solves the problem correctly and afterwards we analyze the running time. 

For the first direction of the correctness proof, assume the algorithm returns ``yes''.
Then the first part of~\cref{lem:combining_solutions} gives a feasible solution with \(k_C+k_V+k_H\ge k\) rectangles.

For the other direction, assume the input instance $(\calB, \calS=\{R_1,\ldots,R_n\}, d, k)$ has a solution. 
As the algorithm guesses all possible extensions for rectangles in $\calC$, it also guesses the choices that correspond to the solution.
By the second part of~\cref{lem:combining_solutions} there is also a guess for the cell
bounds that respects this solution.
The dynamic programs find optimal solutions for the vertical and horizontal problems that do not exceed density $d$ and as the given solution can not exceed density $d$, a solution extending at least $k$ rectangles is found by the algorithm.

Regarding the running time, all pre-processing steps take polynomial time, as argued in~\cref{sbsct:pre_processing}.
Since $|\calC|\in O(dk^4)$, there are $5^{O(dk^4)}$ possible guesses for extensions of rectangles from~$\calC$. 
Then, there are $O(d^2k^8)$ grid cells for which we guess two values from $\{0,\ldots, d\}$, which leads to $(d+1)^2$ guesses for each cell. 
The two dynamic programs take $|\mathcal{Z}|n^{O(d)}d\log (d+1)$, where $|Z|$ denotes the number of grid cells as shown in~\cref{lem:up_dynprog}. 
Thus, we get a total running time of $(d+1)^{O(d^2k^8)} n^{O(d)}d\log (d+1)$.
\end{proof}

\section{W[1]-Hardness for $k$}\label{sec:hardness}
We showed in the previous section that \textsc{Runaway Rectangle Escape} can be solved in~$f(k,d) \cdot n^{O(d)}$ time.
In this section we show that the dependency of~$d$ (or~$k \geq d$) in the exponent of~$n$ is necessary assuming~FPT $\neq$ W[1].
We show this by establishing W[1]-hardness for the combined parameter $k+d$.
Note that due to the assumption that $d < k$, this is equivalent to W[1]-hardness for the parameter $k$ alone.
Our hardness holds even for the special case where all selected rectangles have to be extended in the same fixed direction.
We prove our hardness result by giving a parameterized reduction from \textsc{Grid Tiling with $\le$}, which is defined as follows.
Given integers $\kappa, n \ge 1$, a \emph{cell} is a pair $(i,j) \in [\kappa]\times [\kappa]$ with a nonempty set $S_{i,j} \subseteq [n]\times [n]$ of pairs of numbers called \emph{tiles}.

\defproblem{\textsc{Grid Tiling with $\le$}}{Integers $\kappa, n \ge 1$, for each $(i,j) \in [\kappa]\times[\kappa]$, a nonempty set $S_{i,j} \subseteq [n]\times[n]$ tiles.}{Can one choose a tile $s_{i,j} = (a_{i,j},b_{i,j}) \in S_{i,j}$ for each cell $(i,j)$ such that $a_{i,j} \le a_{i+1,j}$ for $1 \le i < \kappa$ and $1 \le j \le \kappa$, and $b_{i,j} \le b_{i,j+1}$ for $1 \le i \le \kappa$ and $1 \le j < \kappa$.}

In other words, the first coordinate of the chosen tile is non-decreasing for each column, and the second coordinate is non-decreasing for each row.
It is known that \textsc{Grid Tiling with $\le$} is W[1]-hard with respect to $\kappa$~\cite{DBLP:books/sp/CyganFKLMPPS15}.
We reduce \textsc{Grid Tiling with $\le$} parameterized by grid size~$\kappa$ to \dDRRE{} to show the following.

\begin{restatable}{theorem}{hardnessdown}
    \label{thm:hardness-REPdownwards}
	\textsc{Runaway Rectangle Escape}($\downarrow$) is W[1]-hard with respect to $k+d$, even on instances whose input density is exactly $d$, where every rectangle has unit height and all coordinates are integers.
\end{restatable}
We note that we can easily translate an instance of \textsc{Runaway Rectangle Escape}($\downarrow$) to \textsc{Runaway Rectangle Escape} by adding ``walls'' for all other directions.
In the following, we prove~\cref{thm:hardness-REPdownwards} by giving the promised reduction, and we derive~\cref{thm:hardness} from it at the end of~\cref{sec:hardness-correctness}.

\subsection{Warm-Up}\label{sec:hardness-warmup}
\begin{figure}[p]
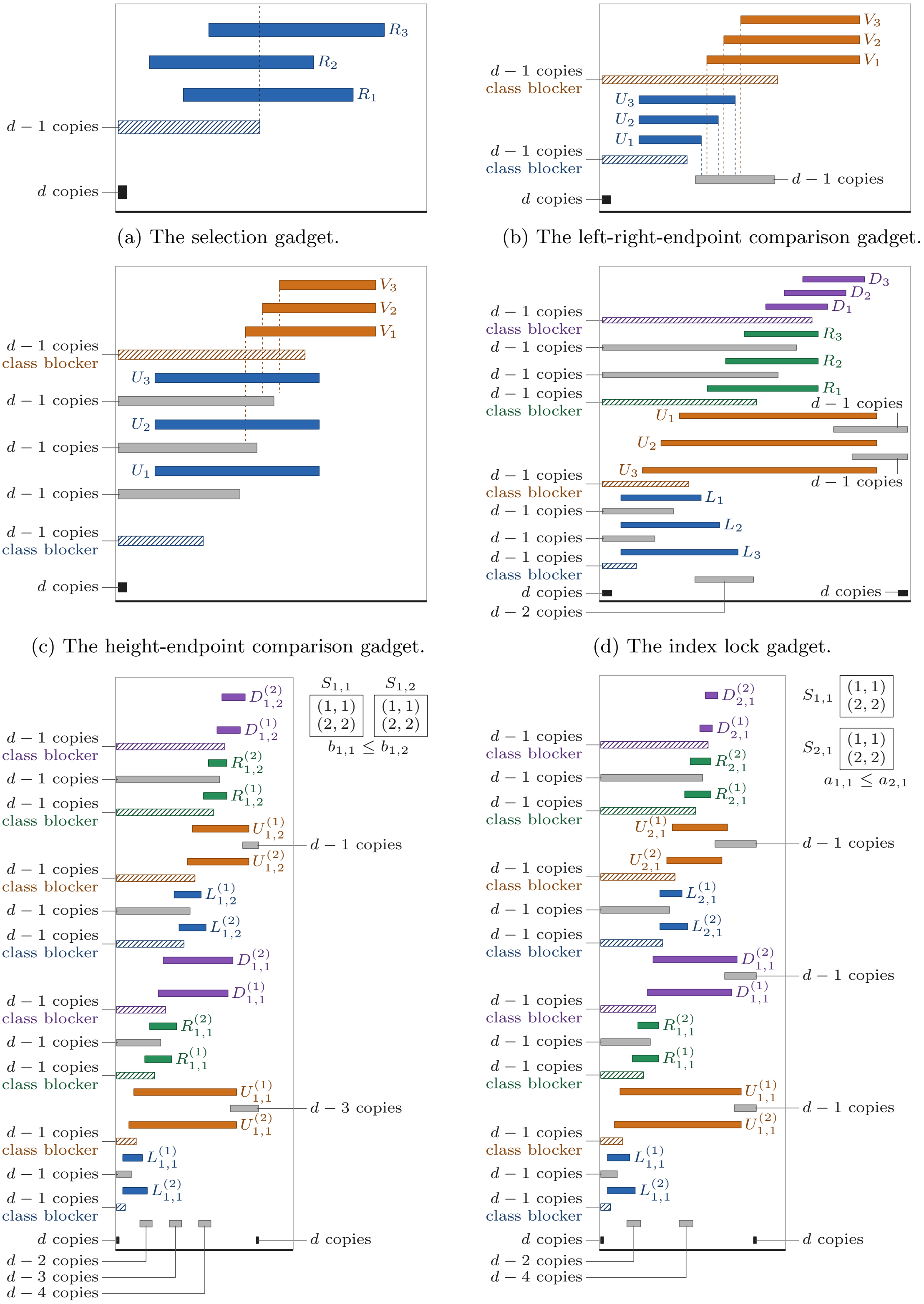

	\centering
	\begin{subfigure}[b]{\dimexpr(\textwidth-12bp)/2\relax}
		\includegraphics[page=29]{figs/rep-gadgets}
		\caption{The selection gadget.}
		\label{fig:overview-selection}
	\end{subfigure}\hfill
	\begin{subfigure}[b]{\dimexpr(\textwidth-12bp)/2\relax}
		\includegraphics[page=30]{figs/rep-gadgets}
		\caption{The left-right-endpoint comparison gadget.}
		\label{fig:overview-endpoint}
	\end{subfigure}

	\medskip
	\begin{subfigure}[b]{\dimexpr(\textwidth-12bp)/2\relax}
		\includegraphics[page=31]{figs/rep-gadgets}
		\caption{The height-endpoint comparison gadget.}
		\label{fig:overview-height}
	\end{subfigure}\hfill
	\begin{subfigure}[b]{\dimexpr(\textwidth-12bp)/2\relax}
		\includegraphics[page=32]{figs/rep-gadgets}
		\caption{The index lock gadget.}
		\label{fig:overview-lock}
	\end{subfigure}

	\medskip
	\begin{subfigure}[b]{\dimexpr(\textwidth-12bp)/2\relax}
		\includegraphics[page=33]{figs/rep-gadgets}
		\caption{Two cells in a row.}
		\label{fig:overview-row}
	\end{subfigure}\hfill
	\begin{subfigure}[b]{\dimexpr(\textwidth-12bp)/2\relax}
		\includegraphics[page=34]{figs/rep-gadgets}
		\caption{Two cells in a column.}
		\label{fig:overview-column}
	\end{subfigure}
	\caption{Overview of the gadgets of the reduction.}
	\label{fig:overview}
\end{figure}

We first give a high-level description of the reduction from \textsc{Grid Tiling with $\le$}.
For each $i,j \in [\kappa]$, let $S_{i,j}$ be the set of tiles of cell $(i,j)$.
We number the tiles of each cell in an arbitrary order as $S_{i,j} = \{(a^{(1)}_{i,j},b^{(1)}_{i,j}),\ldots,(a^{(m_{i,j})}_{i,j},b^{(m_{i,j})}_{i,j})\}$.
We create four rectangles $L^{(q)}_{i,j}$, $U^{(q)}_{i,j}$, $R^{(q)}_{i,j}$, and  $D^{(q)}_{i,j}$ for $q$-th tile, and later we omit the cell indices if it is clear from the context.
We group all rectangles $L^{(q)}$ of cell $(i,j)$ into a class $L_{i,j}$ and analogously define the classes $U_{i,j}$,$R_{i,j}$ and $D_{i,j}$.
Thus, in total we have $4\kappa^2$ classes.

We ensure that at most one rectangle from each class can be extended.
We also add auxiliary blocker rectangles of two types:
the first type, such as the \emph{corner blockers} that we shall introduce later, can be extended in any solution,
and the second type cannot be extended in any solution.
We set $k$ to be $4\kappa^2$ plus the number of blocker rectangles of the first type.
This ensures that precisely one rectangle from each class must be extended in any solution.
We then ensure that if $L^{(q)}$ is extended for some cell, the rectangles extended in the other three classes of that cell are exactly $U^{(q)}$,$R^{(q)}$ and $D^{(q)}$.
Thus, the set of $k$ extended rectangles encodes a choice of one tile from each set $S_{i,j}$.

Since every rectangle has unit height, we can specify it by the $x$-coordinates of its left and right boundaries and the $y$-coordinate of its top boundary.
First, we place all rectangles from the same class one above the other so that they all cross the same vertical line. 
Just below them, we place $d-1$ class blocker rectangles. 
If two rectangles of the same class were extended to the bottom, they would cover the same point of the class blocker on this line, creating density at least $d+1$. See Figure~\ref{fig:overview-selection} and Figure~\ref{fig:selection}\footnote{The appendix contains detailed figures for all gadgets constructed in this section.} for an illustration.

We further use two kinds of comparison gadgets. 
For now, assume that no extension from another class covers the point where we compare the two rectangles.
Later, we will have such rectangles, but the number of such rectangles and how many of these rectangles have to be extended downwards will be known, in which case we will simply reduce the number of comparison blocker rectangles. 
For this intuitive overview, we will ignore the issue and always add $d-1$ comparison blocker rectangles.

The first gadget, the \emph{left-right-endpoint comparison gadget} compares a value $u$ encoded by the right boundary of a rectangle from one class with a value $v$ encoded by the left boundary of a rectangle from another class. 
The first rectangle reaches into a common comparison interval from the left and ends at the mark for $u$, while the second reaches into the interval from the right and starts just after the mark for $v$. 
Below this interval, we place $d-1$ comparison blocker rectangles. The two downward extensions cover a common point of the blocker precisely when $u > v$. Thus, this gadget permits both extensions precisely when $u \leq v$. See Figure~\ref{fig:overview-endpoint} and Figure~\ref{fig:endpoint} for an illustration.

The second gadget, the \emph{height-endpoint comparison gadget} compares a value encoded by the vertical position of a rectangle in a lower class with a value encoded by the left boundary of a rectangle in an upper class. 
See Figure~\ref{fig:overview-height} and Figure~\ref{fig:height} for an illustration. 
We arrange the lower rectangles in increasing order of value from bottom to top. 
For each distinct value $t$ to be tested, we place a set of $d-1$ comparison blocker rectangles just below the rectangles for $t$. 
Consider a point just inside the right end of this blocker.
The extension of a lower rectangle for value $u$ covers this point precisely when $t \leq u$. 
We place the left endpoints of the upper rectangles so that an extension for value $v$ covers the same point precisely when $v < t$. 
Thus, there is a conflict at one of these blockers if and only if $u > v$: in this case, the blocker for $t = u$ witnesses the conflict. 
Reflecting the construction from left to right gives the analogous comparison with a right boundary.

Two points remain: we need to ensure that the four rectangles extended for each cell correspond to the same tile, and we need to place the rectangles for all cells in a single instance of \dDRRE{}.
For the former, fix a cell $(i,j)$, and let $q_X$ be the index chosen in class $X_{i,j}$ for each $X$ in $\{L,U,R,D\}$. 
We enforce the chain of inequalities $q_L \leq q_R \leq q_D \leq q_U \leq q_L$.
The first inequality is enforced by a left-right-endpoint comparison gadget. The other three are enforced by height-endpoint comparison gadgets by comparing the vertical position of one rectangle with the left or right endpoint of another, reversing the order used to encode the indices where needed. 
This chain forces all four indices to be equal. We call this cycle of comparisons an \emph{index lock gadget}. See Figure~\ref{fig:overview-lock} and Figure~\ref{fig:lock} for an illustration.

Lastly, we explain how to arrange the rectangles for all cells in one instance. 
We go through the grid row by row from left to right, taking the classes of each cell in the order $L,U,R,D$. 
Their left ends form a staircase: each class starts higher up and farther to the right than the preceding one, even when we move on to the next row. 
For two neighbors in a row, the rectangles of $R_{i,j}$ end on the same scale on which those of $L_{i,j+1}$ begin. 
Let $(a_{i,j},b_{i,j})$ be the tile chosen for cell $(i,j)$. 
We enforce $b_{i,j} \leq b_{i,j+1}$ using a left-right comparison gadget. See Figure~\ref{fig:overview-row} and Figure~\ref{fig:cells-row} for an example.

To verify that $a_{i,j} \leq a_{i+1,j}$, we let rectangles of class $U$ and $D$ reach farther to the right than any rectangle of class $L$ or $R$.
We arrange their right endpoints column by column. Within each column, we go from bottom to top, taking $D$ before $U$ in each cell. 
Thus, $U_{i+1,j}$ end just before the $D_{i,j}$. 
We place the blockers below the rectangles of $D_{i,j}$, as in Figure~\ref{fig:overview-column} and Figure~\ref{fig:cells-column}. 
Which blockers the chosen rectangle $D^{(q)}_{i,j}$ reaches depends on how high it starts. 
Which of their left ends the chosen $U^{(q)}_{i+1,j}$ covers depends on how far it reaches to the right. This is the reflected version of the height-endpoint comparison gadget, and it enforces $a_{i,j} \leq a_{i+1,j}$. 

\subsection{Formal Construction and Correctness}\label{sec:hardness-correctness}
In this section we give exact coordinates for all rectangles in the instance construction, and show the correctness of all gadgets.

\hardnessdown*

\begin{proof}
	Let $(\kappa, n, (S_{i,j})_{i,j})$ be an instance of \textsc{Grid Tiling with $\le$}, then we construct an instance $(\calB, \calS, d, k)$ of \dDRRE{} where $d = 4\kappa^2 + 1$ and $k = 6\kappa^4 - 3\kappa^3 + 12\kappa^2 + 2$, which we shall explain in detail later. 
	We also assume $n \ge 2$, since otherwise the instance is a trivial yes-instance.
	For each cell, we let $m_{i,j}:=|S_{i,j}|$, and write $S_{i,j} = \{(a^{(1)}_{i,j},b^{(1)}_{i,j}),\ldots,(a^{(m_{i,j})}_{i,j},b^{(m_{i,j})}_{i,j})\}$ in an arbitrary fixed order.
	We further call $q$ the \emph{index} of the tile~$(a^{(q)}_{i,j},b^{(q)}_{i,j})$. 
	Let $m:=\max_{i,j}m_{i,j}$ and $N:=\max\{n,m\}$, so that all indices and all coordinates of tiles lie in~$[N]$. 
	For every cell $(i,j)$ and every \emph{type} $X\in\{L,U,R,D\}$, there is a class $X_{i,j}$ that consists of the $m_{i,j}$ rectangles where $X^{(q)}_{i,j}$ with $q\in[m_{i,j}]$ corresponds to the tile $(a^{(q)}_{i,j},b^{(q)}_{i,j})$.
	We further construct gadgets as explained in Section~\ref{sec:hardness-warmup} and add auxiliary blocker rectangles. 
	
	To make sure all gadgets do not interfere with each other, we first need to create enough space between rectangles and classes, specifically we have, $\dcls = 8N^2$ and~$\dgrid := (4\kappa^2+1) \cdot \dcls$, respectively. 
	The space $\dcls$ separates consecutive classes for both horizontal and vertical separation.
	We will further need another space $\dgrid$ as an offset to separate the right endpoints for rectangles of classes $U$ and $D$ as mentioned before. 
	Let $X_{B}$ be larger than every right endpoint of a class rectangle and $Y_B$ be higher than every top endpoint of any rectangle, we have $\calB = [0, X_B+2)\times[0,Y_B)$.
	
	In the construction, we also have two different orders for cells, matching the two arrangements described in Section~\ref{sec:hardness-warmup}. The \emph{row-based index} $\nurow(i,j):= \kappa(i-1)+j$ numbers cells row by row from the first row and from the left to the right. The \emph{column-based index} $\nucol(i,j):= \kappa(j-1) + \kappa + 1 - i$ numbers cells column by column from the first column and from the bottom to the top. 
	
	\paragraph*{Main class rectangles.} For a specific class $X_{i,j}$ where $X \in \{L,U,R,D\}$, we first give base coordinates for left, right and top endpoints. 
	We denote them by $\ell(X_{i,j}), r(X_{i,j})$ and $t(X_{i,j})$ respectively.
	All rectangles $X^{(q)}_{i,j}$ of class $X_{i,j}$ would positively deviate from base coordinates according to the index value $q$ and values from tile $(a^{(q)}_{i,j},b^{(q)}_{i,j})$.
	We also emphasize that the base coordinate does not correspond to a rectangle in the instance.
	In particular,
	\begin{itemize}
		\item $L_{i,j}$: let $\nurow(L_{i,j}) = 4\nurow(i,j) - 3$,
		then 
		\begin{itemize}
			\item $\ell(L_{i,j}) = \nurow(L_{i,j})\cdot \dcls$. 
			\item $r(L_{i,j}) = \ell(R_{i,j})$. We will construct a left-right-endpoint comparison gadget between right endpoints of rectangles of $L_{i,j}$ and left endpoints of those of $R_{i,j}$.
			\item $t(L_{i,j}) = \nurow(L_{i,j})\cdot \dcls$. 
			For all classes, each one uses the same base coordinate for its left endpoints and tops for simplicity of separation. Classes within a cell are ordered in the form of $L, U, R, D$, and any consecutive class is $\dcls$ apart both horizontally and vertically.
		\end{itemize}
		\item $U_{i,j}$: let $\nurow(U_{i,j}) = 4\nurow(i,j) - 2$, and $\nucol(U_{i,j}) = 2\nucol(i,j)$. Further recall $\dgrid = (4\kappa^2+1)\cdot\dcls$,
		\begin{itemize}
			\item $\ell(U_{i,j}) = \nurow(U_{i,j})\cdot \dcls$.
			\item $r(U_{i,j}) = \dgrid + \nucol(U_{i,j})\cdot\dcls$. Note that we have $4\kappa^2$ classes in total, the offset $\dgrid$ thus makes sure that right endpoints of $U_{i,j}$ and $D_{i,j}$ for any cell $(i,j)$ are to the right of all left endpoints and further to the right of all right endpoints of classes $L_{i,j}$ and $R_{i,j}$.  
			\item $t(U_{i,j}) = \nurow(U_{i,j})\cdot \dcls$.
		\end{itemize}
		\item $R_{i,j}$: let $\nurow(R_{i,j}) = 4\nurow(i,j) - 1$, then 
		\begin{itemize}
			\item $\ell(R_{i,j}) = \nurow(R_{i,j})\cdot \dcls$.
			\item For $j < \kappa$, $r(R_{i,j}) = \ell(L_{i,j+1})$, otherwise $r(R_{i,\kappa}) = \ell(L_{i+1,1})$ for $i < \kappa$, and specifically, $r(R_{\kappa,\kappa}) = (4\kappa^2 + 1)\cdot\dcls$.
			We will construct a left-right-endpoint comparison gadget between right endpoints of $R_{i,j}$ and left endpoints of $L_{i,j+1}$.
			\item $t(R_{i,j}) = \nurow(R_{i,j})\cdot \dcls$.
		\end{itemize}
		\item $D_{i,j}$: let $\nurow(D_{i,j}) = 4\nurow(i,j)$, and $\nucol(D_{i,j}) = 2\nucol(i,j)-1$, then
		\begin{itemize}
			\item $\ell(D_{i,j}) = \nurow(D_{i,j})\cdot \dcls$.
			\item $r(D_{i,j}) = \dgrid + \nucol(D_{i,j})\cdot\dcls$.
			\item $t(D_{i,j}) = \nurow(D_{i,j})\cdot \dcls$.
		\end{itemize}
	\end{itemize}
	Then for each tile $(a^{(q)}_{i,j}, b^{(q)}_{i,j})$ from cell $(i,j)$, we have four rectangles $X^{(q)}_{i,j}$ for $X \in \{L,U,R,D\}$ as $\left[\ell(X^{(q)}_{i,j}), r(X^{(q)}_{i,j})\right) \times \left[t(X^{(q)}_{i,j})-1, t(X^{(q)}_{i,j})\right)$ where:
	\begin{itemize}
		\item $L^{(q)}_{i,j}$:
		\begin{itemize}
			\item $\ell(L^{(q)}_{i,j}) = \ell(L_{i,j}) + 4b^{(q)}_{i,j} + 1$. 
			\item  $r(L^{(q)}_{i,j}) = r(L_{i,j}) + 4q$.
			\item  $t(L^{(q)}_{i,j}) = t(L_{i,j}) + 4(N + 1 - q)$.
		\end{itemize}
		\item $U^{(q)}_{i,j}$:
		\begin{itemize}
			\item $\ell(U^{(q)}_{i,j}) = \ell(U_{i,j}) + 4(N + 1 - q)$. 
			\item  $r(U^{(q)}_{i,j}) = r(U_{i,j}) + 4(N + 1 - a^{(q)}_{i,j}) + 1$.
			\item  $t(U^{(q)}_{i,j}) = t(U_{i,j}) + 4(N + 1 - q)$.
		\end{itemize}
		\item $R^{(q)}_{i,j}$:
		\begin{itemize}
			\item $\ell(R^{(q)}_{i,j}) = \ell(R_{i,j}) + 4q + 1$. 
			\item  $r(R^{(q)}_{i,j}) = r(R_{i,j}) + 4b^{(q)}_{i,j}$.
			\item  $t(R^{(q)}_{i,j}) = t(R_{i,j}) + 4q$.
		\end{itemize}
		\item $D^{(q)}_{i,j}$:
		\begin{itemize}
			\item $\ell(D^{(q)}_{i,j}) = \ell(D_{i,j}) + 4q$. 
			\item  $r(D^{(q)}_{i,j}) = r(D_{i,j}) + 4q + 1$.
			\item  $t(D^{(q)}_{i,j}) = t(D_{i,j}) + 4(a^{(q)}_{i,j}N + q)$.
		\end{itemize}
	\end{itemize}
	\paragraph*{Corner blockers.} Besides rectangles corresponding to tiles, we still need to add extra auxiliary rectangles to construct gadgets as we have shown in Section~\ref{sec:hardness-warmup}. 
	We start with corner blockers.
	We construct two corner blockers as $d$ copies of $[1,2) \times [1,2)$ and $d$ copies of $[X_B, X_B+1) \times [1,2)$. 
	Most auxiliary rectangles, including the class blockers, are blocked by either the bottom left corner blocker or the bottom right one.
	
	\paragraph*{Class blockers.}For any rectangle $X^{(q)}_{i,j} \in X_{i,j}$ where $X \in \{L,U,R,D\}$, we note that $\ell(X_{i,j}) < \ell(X^{(q)}_{i,j}) < \ell(X_{i,j}) + \dcls$, and $t(X_{i,j}) + 4 \le t(X^{(q)}_{i,j})$.
	Then for each class $X_{i,j}$, we construct its class blocker as $d-1$ copies of $[1, \ell(X_{i,j}) + \dcls) \times [t(X_{i,j})+1, t(X_{i,j})+2)$.
	It is clear that none of the copies can be extended downward because of the bottom-left corner blocker, and also if more than one rectangle is extended from a single class $X_{i,j}$, it will incur a conflict.
	To see why we construct exactly $d-1$ copies, we also argue that for any rectangle of some class lying above the class blocker for $X_{i,j}$, its left endpoint is strictly larger than $\ell(X_{i,j}) + \dcls$. 
	In other words, no other extensions above the class blocker will overlap with it horizontally.
	
	We choose the value of $k$ such that each class has to contribute at least one extended rectangle, which we will also show later. With class blockers, this translates to that each class would extend exactly one rectangle of it, and we assume this in the analysis of the following gadgets.
	
	\paragraph*{Index lock.} We then construct gadgets between classes for a single cell $(i,j)$. 
	For a class $X$, we denote by $q_{X}$ the corresponding index of the extended rectangle.
	\begin{itemize}
		\item $q_{L} \le q_{R}$: we construct a left-right-endpoint comparison gadget between $r(L^{(q)}_{i,j})$ and $\ell(R^{(q)}_{i,j})$.
		
		Recall that $r(L_{i,j}) = \ell(R_{i,j})$, $r(L^{(q)}_{i,j}) = r(L_{i,j}) + 4q$ and $\ell(R^{(q)}_{i,j}) = \ell(R_{i,j}) + 4q + 1$.
		This ensures that rectangles extended of $L_{i,j}$ and $R_{i,j}$ are horizontally overlapped if and only if $q_{L} > q_{R}$.
		To forbid the pattern, we construct $d - 2\nurow(i,j)$ copies of $[\ell(R_{i,j}), \ell(R_{i,j})+\dcls) \times [1, 2)$.
		We note this blocker horizontally covers all relevant endpoints.
		
		For the number of copies, we first note that every other classes $L_{i',j'}$ and $R_{i',j'}$ for any $i',j'$ and classes $U_{i',j'}$ and $D_{i',j'}$ for $\nurow(i',j') > \nurow(i,j)$ are not horizontally overlapped with the blocker because of the separation $\dcls$.
		On the other hand, any extension of class $U_{i',j'}$ and $D_{i',j'}$ where $\nurow(i',j') < \nurow(i,j)$, as well as $U_{i,j}$, will horizontally cover the blocker.
		If we do not take these extensions into account, then there are more than needed conflicts over the blocker, which invalidates the gadget.
		There are $2(\nurow(i,j)-1)+1$ such extensions, and in total we have $d - 1 - (2(\nurow(i,j)-1)+1) = d - 2\nurow(i,j)$ copies left.
		\item $q_{R} \le q_{D}$: we construct a height-endpoint comparison gadget between $t(R^{(q)}_{i,j})$ and $\ell(D^{(q)}_{i,j})$ where $R_{i,j}$ is the lower class and $D_{i,j}$ is the higher class. 
		We recall that $\ell(D^{(q)}_{i,j}) = \ell(D_{i,j}) + 4q$, then for each $1 < q \le m_{i,j}$, we construct $d-1$ copies of $\left[1, \ell(D^{(q)}_{i,j}) - 3\right) \times \left[t(R^{(q)}_{i,j})-3, t(R^{(q)}_{i,j})-2\right)$ as the comparison blocker for rectangle $R^{(q)}_{i,j}$.
		We note that $\ell(D^{(q)}_{i,j}) - 3 = \ell(D^{(q-1)}_{i,j}) + 1$ for $q > 1$, and we just omit the blocker for $q = 1$ since $R^{(1)}_{i,j}$ is always allowed to be extended in the inequality.
		These similarly apply in the construction of other height-endpoint comparison gadgets below. 
		
		To see how the gadget enforces the inequality, suppose the extended rectangle of class $D_{i,j}$ has index $q_{D}$, then it will horizontally overlap with all comparison blockers corresponding to the index value $q'$ where $q' > q_{D}$, but not those with index value no more than $q_D$.
		From the other view, note that the comparison blocker with index value $q'$ lies just below the rectangle $R^{(q')}_{i,j}$ and above $R^{(q'-1)}_{i,j}$, it is horizontally overlapped with all rectangles $D^{(q'')}_{i,j}$ where $q'' \le q' - 1$.
		Thus, let $q_{R}$ be the index value of the extended rectangle of $R_{i,j}$, there is no conflict between $R_{i,j}$ and $D_{i,j}$ in the extension if and only if $q_{R} \le q_{D}$.
		
		Since we construct the blocker from the left boundary of the bounding box, by construction of left endpoints of all classes, only $D_{i,j}$ is horizontally overlapped with comparison blockers from above.
		Then we could have exactly $d-1$ copies.
		
		\item $q_{D} \le q_{U}$: we construct a height-endpoint comparison gadget between $t(U^{(q)}_{i,j})$ and $r(D^{(q)}_{i,j})$ where $U_{i,j}$ is the lower class and $D_{i,j}$ is the higher class. 
		We recall that $r(D^{(q)}_{i,j}) = r(D_{i,j}) + 4q + 1$, then similarly for each $1 \le q < m_{i,j}$, we construct $d- 1 - 2(\kappa - i + 1)(\kappa - j)$ copies of $\left[r(D^{(q)}_{i,j}) +3,X_B+1\right) \times\left[t(U^{(q)}_{i,j})-3, t(U^{(q)}_{i,j})-2\right)$ as the comparison blocker for rectangle $U^{(q)}_{i,j}$.
		
		Also recall that $t(U^{(q)}_{i,j}) = t(U_{i,j}) + 4(N + 1 - q)$, then the inequality is reversed since we vertically arrange rectangles from $U_{i,j}$ in the decreasing order by the index value.
		As mentioned before, we also have $r(D^{(q)}_{i,j}) + 3 = r(D^{(q+1)}_{i,j}) - 1$.
		Other than that, the gadget works similarly as above.
		
		For the number of copies, we need to consider how many classes horizontally overlap with the comparison blocker from above.
		Firstly, only classes $X_{i',j'}$ with $\nurow(i',j') > \nurow(i,j)$ are relevant since otherwise they are below the comparison blockers.
		Then by the value of $\dgrid = (4\kappa^2 + 1)\cdot \dcls$, any rectangles of classes $L_{i,j}$ and $R_{i,j}$ have right endpoints to the left of any right endpoints of rectangles of classes $U_{i,j}$ and $D_{i,j}$, so we can focus on these two later classes.
		What is more, recall that $r(U_{i,j})$ and $r(D_{i,j})$ depend on the column index $\nucol(i,j)$, similarly only classes $U_{i',j'}$ and $D_{i',j'}$ with $\nucol(i',j') > \nucol(i,j)$ are relevant.
		Finally, the number of classes that are horizontally overlapped with the comparison blockers is $2|\{(i',j') \mid \nurow(i',j') > \nurow(i,j) \wedge \nucol(i',j') > \nucol(i,j)\}| = 2(\kappa - i + 1)(\kappa - j)$.
		By removing correspondingly many copies, we have $d - 1 - 2(\kappa - i + 1)(\kappa - j)$ copies of comparison blockers left for each rectangle.
		
		\item $q_{U} \le q_{L}$:  we construct a height-endpoint comparison gadget between $t(L^{(q)}_{i,j})$ and $\ell(U^{(q)}_{i,j})$ where $L_{i,j}$ is the lower class and $U_{i,j}$ is the higher class. 
		We recall that $\ell(U^{(q)}_{i,j}) = \ell(U_{i,j}) + 4(N + 1 - q)$, then for each $1 \le q < m_{i,j}$, we construct $d - 1$ copies of $\left[1, \ell(U^{(q)}_{i,j})-3\right) \times \left[t(L^{(q)}_{i,j}) - 3, t(L^{(q)}_{i,j}) - 2\right)$ as the comparison blocker for rectangle $L^{(q)}_{i,j}$.
		
		The gadget works exactly same as the one above, but mirrored to the left. 
		With the same argument for the gadget between $R_{i,j}$ and $D_{i,j}$, we construct exactly $d-1$ copies of each comparison blocker.
	\end{itemize}
	
	\paragraph*{Horizontal comparison.} As mentioned in Section~\ref{sec:hardness-warmup}, to enforce inequality of the $b$-values of tiles between horizontally neighbored cells, we construct a left-right-endpoint comparison gadget between $r(R^{(q)}_{i,j})$ and $\ell(L_{i,j+1})$ for $j < \kappa$. 
	Recall that $r(R^{(q)}_{i,j}) = r(R_{i,j}) + 4b^{(q)}_{i,j} = \ell(L_{i,j+1}) + 4b^{(q)}_{i,j}$ and $\ell(L^{(q)}_{i,j+1}) = \ell(L_{i,j+1}) + 4b^{(q)}_{i,j+1} + 1$, we construct $d- 2\nurow(i,j) - 1$ copies of $[\ell(L_{i,j+1}), \ell(L_{i,j+1})+\dcls) \times [1,2)$ as comparison blockers.
	The analysis of the gadget is similar to the left-right-endpoint gadget between $L_{i,j}$ and $R_{i,j}$ within a single cell.
	Then let $R^{(q)}_{i,j}$ and $L^{(q')}_{i,j+1}$ be extended rectangles respectively, there is no conflict over the comparison blocker if and only if $b^{(q)}_{i,j} \le b^{(q')}_{i,j+1}$.
	
	What is different here is that the classes $U_{i,j}$ and $D_{i,j}$ are both horizontally overlapped with the blocker, and no more other classes are relevant compared to before. 
	Consequently, we further reduce one more copy of the blocker, and we have $d- 2\nurow(i,j) - 1$ copies left.
	
	\paragraph*{Vertical comparison.} For the inequality of $a$-value of tiles between vertically neighbored cells, we construct a height-endpoint comparison gadget between $t(D^{(q)}_{i,j})$ and $r(U^{(q)}_{i+1,j})$ where $D_{i,j}$ is the lower class and $U_{i+1,j}$ is the higher class for $i < \kappa$.
	We first recall that $t(D^{(q)}_{i,j}) = t(D_{i,j}) + 4(a^{(q)}_{i,j}N + q)$ where we vertically order them first by corresponding $a^{(q)}_{i,j}$ then by index $q$. Since the gadget compares $a^{(q)}_{i,j}$, we construct comparison blocker for each $a^{(q)}_{i,j}$ instead of index $q$.
	Further recall that $r(U^{(q)}_{i+1,j}) = r(U_{i+1,j}) + 4(N + 1 - a^{(q)}_{i+1,j}) + 1$.
	Then for each distinct value $a^{(q)}_{i,j}$ from tiles $S_{i,j}$, we construct $d- 1 - 2(\kappa - i + 1)(\kappa - j)$ copies of $\left[r(U_{i+1,j}) + 4(N + 1 - (a^{(q)}_{i,j}-1)), X_B + 1\right) \times \left[t(D_{i,j}) + 4a^{(q)}_{i,j}N + 1, t(D_{i,j}) + 4a^{(q)}_{i,j}N + 2\right)$ as comparison blockers.
	The analysis of the number of copies is the same as before.
	
	Again let $D^{(q)}_{i,j}$ and $U^{(q')}_{i+1,j}$ be extended rectangles respectively, by construction of comparison blockers, $U^{(q')}_{i+1,j}$ corresponding to the value $a^{(q')}_{i+1,j}$ horizontally overlaps with exactly all comparison blockers with value strictly larger than $a^{(q')}_{i+1,j}$.
	And $D^{(q)}_{i,j}$ corresponding to the value $a^{(q)}_{i,j}$ lies vertically just above the blocker with value $a^{(q)}_{i,j}$.
	In other words, there is no conflict between $D_{i,j}$ and $U_{i+1,j}$ if and only if $a^{(q)}_{i,j} \le a^{(q')}_{i+1,j}$.
	
	\paragraph*{The number of blockers}Recall that $d = 4\kappa^2 + 1$, and we can extend corner blockers and left-right-endpoint comparison blockers for free in the instance since there are no rectangles below them.
	For any other blockers, they cannot be extended because of the corner blockers.
	In particular, we have $2d$ copies of corner blockers, and let $F$ denote the number of copies of left-right-endpoint comparison blockers, we have
	\[F = \sum_{(i,j) \in [\kappa]^2} \left(d - 2\nurow(i,j)\right) + \sum_{i\in [\kappa], j \in [\kappa-1]} \left(d - 2\nurow(i,j) - 1\right) = \kappa(2\kappa-1)(d-\kappa^2 -1).\]
	We then note $4\kappa^2 + 2d + F = 6\kappa^4 - 3\kappa^3 + 12\kappa^2 + 2 = k$ where we use $d = 4\kappa^2 + 1$.
	
	Overall, we have $O(\kappa^2Nd) = O(\kappa^4N)$ many rectangles.
    Let $A$ be a set of all coordinate values in tiles across all cells, and let $r(x)$ be the rank of $x \in A$ in increasing order.
    Note that we can replace each tile $(a,b)$ with $(r(a),r(b))$ preserving all tiling inequalities.
    Recall that $N = \max\{n,\max_{i,j}|S_{i,j}|\}$,
    and this compression gives $N \le 2\sum_{(i,j) \in [\kappa]^2}m_{i,j}$.
	Thus the construction can be computed in polynomial time.
	
	\paragraph*{Correctness.}
    We first show that the input density is at most~$d$.
    Note that the main rectangles occupy distinct unit-height bands with upper endpoints divisible by four.
    All blocker rectangles have heights of the form~$[4v+1,4v+2)$, and non-identical blocker rectangles at the same height have disjoint~$x$-coordinates.
    Moreover, there are at most~$d$ pairwise identical blocker rectangles.
    Since there are exactly~$d$ identical (free) blockers in the lower left corner, the input density is exactly~$d$.
    Now assume the tiles $s_{i,j} = (a^{(q_{i,j})}_{i,j}, b^{(q_{i,j})}_{i,j})$ form a solution of the instance of \textsc{Grid Tiling with $\le$}.
    We next show that we can extend rectangle $X^{(q_{i,j})}_{i,j}$ for every cell $(i,j)$ and all copies of the free blockers.
	Note that the overall number of extended rectangles here is $k$.
	For the density limit, we extend the rectangle with the same index value, thus there will be no conflict from the comparison gadgets within a cell.
	For comparison between cells, since $\{s_{i,j}\}_{i,j}$ is a solution, then $a^{(q_{i,j})}_{i,j} \le a^{(q_{i+1,j})}_{i+1,j}$ for $i < \kappa$ and $b^{(q_{i,j})}_{i,j} \le b^{(q_{i,j+1})}_{i,j+1}$ for $j < \kappa$.
	This ensures that no conflicts exist in the comparison gadgets between cells. 
    Further note that $d = 4\kappa^2 + 1$, thus the extensions from all main class rectangles will not incur a conflict.
    And from the number of copies of different blocker rectangles, those extensions will also not cover more than $d$ times there.
    Overall, the extension is feasible and thus gives a solution to the constructed instance of \dDRRE{}.
	
	Conversely, suppose we have a valid extension from the constructed instance of \dDRRE{}.
	By the construction of class blockers, in the instance, every class $X_{i,j}$ for $X \in \{L,U,R,D\}$ can extend at most one rectangle from it. 
	And by the value of $k$, every class has to contribute at least one rectangle to the extension.
	As a result, every class extends exactly one rectangle.
	Further by the construction of index lock gadgets for each cell $(i,j)$, extended rectangles $X^{(q_{i,j})}_{i,j}$ from all four classes $L,U,R,D$ have exactly the same index value.
	This translates to a selection of tiles as $s_{i,j} = (a^{(q_{i,j})}_{i,j}, b^{(q_{i,j})}_{i,j})$.
	Since the extension does not have any conflict, the comparison gadgets between cells ensure the desired inequality between tiles.
	
	Generally, $(\kappa, n, (S_{i,j})_{i,j})$ is a yes-instance if and only if the correspondingly constructed instance $(\calB, \calS, d, k)$ is a yes-instance where $k + d = \kappa^{O(1)}$.
\end{proof}

It remains to show how Theorem~\ref{thm:hardness-REPdownwards} implies Theorem~\ref{thm:hardness}.

\mainhardness*

\begin{proof}
	Given an instance $(\calB,\calS,d,k)$ of \dDRRE{}, we can always add $d$ copies of coincident rectangles that lie to the left of all rectangles from $\calS$ and vertically cover all of them as well.
	This similarly applies to the upward and rightward directions, and blocking rectangles for different directions can be disjoint.
	Denote by $\calS'$ the union of $3d$ blocking rectangles and $\calS$, and we can in polynomial time construct an instance $(\calB',\calS',d,k+3d)$ for \RRE{}, where $\calB'$ need to be slightly bigger than $\calB$ to allow the walls to fit in.
	We note that any rectangle from $\calS$ in the new instance can only be extended downwards, otherwise its extension exceeds the density limit $d$.
	Then the instance is a yes-instance for \RRE{} if and only if $(\calB,\calS,d,k)$ is a yes-instance for \dDRRE{}.
\end{proof}

\section{Disjoint Runaway Rectangle Escape}

In this section, we show that \textsc{Disjoint Runaway Rectangle Escape}, that is, the special case of \textsc{Runaway Rectangle Escape} with~$d=1$, can be solved in~$O(\frac{n^2 \poly(\log \log n)}{\log^2 n})$.
To this end, we first study a variant of the problem where each rectangle is a single point.
We study the special case where each input point has a unique~$x$-coordinate and a unique~$y$-coordinate and all of these coordinates are integers in~$[n]$.
Since in this problem the answer is always yes if~$k \leq n$ as all points can be extended to the bottom, we will also give each point an explicit set of legal directions in the input.
The problem is therefore formally defined as follows.

\defproblem{\textsc{Runaway Point Escape}}{A set~$\mathcal{S} = \{p_1,p_2,\ldots,p_n\}$ of~$n$ points, where~$p_i = (x_i,y_i)$, $x_i,y_i \in [n]$, and~$x_i \neq x_j$ and~$y_i \neq y_j$ for all~$i \neq j \in [n]$, for each point~$p_i$ a set~$\delta_i \subseteq \{\downarrow,\leftarrow,\uparrow,\rightarrow\}$ of legal directions, and a positive integer~$k$.}{Can~$k$ points in~$\mathcal{S}$ be extended in a legal direction to coordinate either~$0$ (for~$\downarrow, \leftarrow$) or~$n+1$ (for~$\uparrow, \rightarrow$) such that no two constructed line segments intersect?}

We mention that Palios~\cite{Palios97} studied the variant in which coordinates are not unique, all four directions are legal for each point, and an extension of a selected point may pass through unselected points.
He designed an~$O(n^2 \log n)$-time algorithm for it, which, to the best of our knowledge, remains the fastest known algorithm for it prior to our work.
Our algorithm can also be adapted for this variant.
For ease of presentation, we first show how to solve the special case and present the argument for the general problem afterwards.
The running time we achieve for this problem is also~$O(\frac{n^2 \poly(\log \log n)}{\log^2 n})$, so we also get an improvement here, which we consider to be of independent interest.

Before we investigate \textsc{Runaway Point Escape}, we first present a simple reduction from \textsc{Disjoint Runaway Rectangle Escape} to \textsc{Runaway Point Escape}.
In a nutshell, the reduction first checks that the input density is not already larger than one.
If it is, the instance is a trivial no-instance.
Second, it computes for each rectangle whether it can be extended to the top, bottom, left and/or right without intersecting any other input rectangle.
Third, it chooses a point inside each rectangle.
For this high-level overview imagine a point chosen at random such that no two chosen points have the same~$x$-coordinate or the same~$y$-coordinate.
It then sorts all chosen points by both their~$x$-coordinate and by their~$y$-coordinate.
Say the point chosen in rectangle~$R_a$ is the~$i$th point in terms of~$x$-coordinate and the~$j$th point in terms of $y$-coordinate.
Then, the reduction places a point~$p_a$ at~$(i,j)$.
The set~$\delta_a$ of legal directions for this point is precisely the set of directions in which~$R_a$ can be extended as computed above. 
We will show in the proof of \cref{thm:disjoint} at the end of the section that~$k$ points in the constructed instance can escape in legal directions if and only if~$k$ rectangles in the original instance can be extended without creating a point of density~$2$ and that this reduction can be computed in~$O(n \log n)$ time.
Before doing so, we first show how to solve \textsc{Runaway Point Escape} in~$o(n^2)$ time.

Our proof of an~$o(n^2)$-time algorithm for \textsc{Runaway Point Escape} proceeds in four stages.
First, we solve the variant of \textsc{Runaway Point Escape} where each set of legal directions is a subset of two fixed adjacent directions (like~$\downarrow$ and~$\leftarrow$).
We construct a set of rectangles whose density at a point~$(x,y)$ gives the optimum value for the corresponding instance of \textsc{Runaway Point Escape}.
For example, for the directions~$\downarrow$ and~$\leftarrow$, we only consider points~$p_i$ with~$x_i\leq x$ and~$y_i\leq y$.
The second step is to observe that any optimal solution has one of four structures.
These structures have been observed before~\cite{AAB+26,ShahmohammadiSZ16} and they can be partitioned into two parts each containing two structures that are rotations/reflections of each other.
In the third step, we find optimal horizontally and vertically separated solutions by considering~$O(n)$ instances in which only three directions are allowed.
A dynamic program reduces these computations to~$O(n)$ queries to the representations from the first step, which we can answer in~$O(n\log n)$ time in total.
In the fourth step, we combine the four sets of rectangles for the four possible pairs of adjacent directions from the first step into a single set of four-dimensional hyperrectangles.
We then use an algorithm by Chan~\cite{Chan13} to find a point of maximum density.
This maximum-density point corresponds to an optimal solution of one of the two remaining structures and tells us precisely which four instances yield such an optimal solution.
By running the first algorithm on these four instances and combining the solutions, we can also return an optimal solution in this case.
The algorithm for the fourth and final structure is then completely analogous.

With the high-level intuition established, let us start describing the results in detail.
We start with the algorithm for two adjacent legal directions.
To this end, we will assume that all legal directions are a subset of~$\{\downarrow,\leftarrow\}$ as the other three cases are completely analogous.
As described above, we do not only want to solve a single instance, but build a representation that allows us to solve many instances quickly after~$O(n \log n)$ preprocessing time.
For~${(x,y) \in [0,n+1) \times [0,n+1)}$, let
\begin{align*}
    S_{x,y}&=\{p_i\in \mathcal{S} \mid x_i\leq x \land \ y_i\leq y\},\\
    P_{x,y}&=\{p_i\in \mathcal{S}\mid x_i\leq x \land \ y_i > y\},\\
    Q_{x,y}&=\{p_i\in \mathcal{S}\mid x_i > x \land \ y_i > y\}, \text{ and}\\
    R_{x,y}&=\{p_i\in \mathcal{S} \mid x_i > x \land \ y_i \leq y\}.
\end{align*}
The instances we want to solve are of the following form: given a point~$(x,y)$, what is the maximum number of points contained in~$S_{x,y}$ that can be extended in directions in~$\delta_i \cap \{\downarrow,\leftarrow\}$ without intersection? For the other three different pairs of adjacent directions, we use the other three sets.
We next reduce \textsc{Runaway Point Escape} to \textsc{Independent Set} in a certain bipartite graph.
We add a vertex for each combination of a point~$p_i$ in the described rectangle and a legal direction~$\delta \in \delta_i \cap \{\downarrow,\leftarrow\}$ for that point.
We add an edge between two vertices if and only if extending the two respective points in the two respective directions leads to an intersection (which might be the point~$p_i$ if the two vertices correspond to~$p_i$ and one corresponds to~$\downarrow$ and the other to~$\leftarrow$).
Note that the graph is bipartite as all vertices corresponding to~$\downarrow$ form an independent set and all vertices corresponding to~$\leftarrow$ form an independent set.
This holds true as all~$x$- and~$y$-coordinates are unique.
Moreover, an independent set of size~$k$ corresponds to a set of~$k$ extensions of~$k$ distinct points that pairwise do not intersect and vice versa.
Let~$N$ be the number of vertices created.
It is well known that the size of a maximum independent set in a graph with~$N$ vertices is~$N - c$, where~$c$ is the size of a minimum vertex cover.
Due to K{\H o}nig's theorem, the size of a minimum vertex cover in a bipartite graph has the same size as a maximum matching and therefore the size of a maximum independent set is~$N$ minus the size of a maximum matching.
Note that computing a maximum matching in a bipartite graph can be done in polynomial time but the graph can have~$\Theta(n^2)$ edges.
However, in this specific case, a maximum-cardinality matching in the graph can be computed in~$O(n\log n)$ time~\cite{Plaxton13}.
We will not use the algorithm as we also need an additional property from the maximum matching: for each point~$(x,y)$, we require that the restriction of the matching to the graph representing extensions of points in~$S_{x,y}$ is a maximum matching in the corresponding subgraph.
We next show how to compute such a matching in~$O(n \log n)$ time.

The main intuition behind computing this matching is to observe that two line segments intersect if and only if one corresponds to extending some point~$(x_1,y_1)$ downwards and the other corresponds to extending a point~$(x_2,y_2)$ to the left, $x_1 \leq x_2$, and~$y_1 \geq y_2$.
Now consider the line segment that corresponds to extending the point~$(x_2,y_2)$ to the left.
The corresponding vertex has edges to all vertices representing extending points~$(x_3,y_3)$ downwards where~$x_3 \leq x_2$ and~$y_3 \geq y_2$.
If the point~$(x_2,y_2)$ is contained in our desired rectangle with corner point~$(x,y)$, then it holds that~$x_3 \leq x_2 \leq x$.
So we want to consider the line segment corresponding to extending~$(x_3,y_3)$ downwards if and only if~$y_3 \leq y$.
We sweep the points from left to right.
At $p_i$, we first insert its downward extension if it is legal.
If its leftward extension is legal, we match it to the unmatched downward extension of lowest starting height at least~$y_i$ among all stored downward extensions, if one exists.
We show in the proof of \cref{lem:representation} that this matching is maximum after restriction to any~$S_{x,y}$.
Thus we could answer a query in $O(n)$ time by counting the legal extensions from~$S_{x,y}$ and subtracting the number of matching edges with both endpoints among them.
In order to further speed up this process, we represent the bipartite graph and the matching as a problem of computing the density of a point in an instance of overlapping rectangles.
To this end, consider the case where two vertices are matched where one vertex corresponds to extending a point~$(x_1,y_1)$ downwards and the other corresponds to extending a point~$(x_2,y_2)$ to the left.
This matched pair contributes one to the maximum independent set if and only if at least one of the points~$(x_1,y_1)$ and~$(x_2,y_2)$ is contained in the rectangle bounded by~$(0,0)$ and~$(x,y)$.
Assume first that~$(x_1,y_1) \neq (x_2,y_2)$.
Note that this implies~$x_1 \neq x_2$ and~$y_1 \neq y_2$.
Assume without loss of generality that~$x_1 \leq x_2$ and~$y_1 \geq y_2$.
We add two rectangles.
One has opposite corners~$(x_1,y_1)$ and~$(n+1,n+1)$.
The other has opposite corners~$(x_2,y_2)$ and~$(n+1,y_1)$ and we assume that rectangles are again defined as Cartesian products of two half-open intervals so that e.g.\ the point~$(x_2,y_1)$ is only contained in the first rectangle.
If a vertex is unmatched in our matching and corresponds to extending a point~$(x_1,y_1)$ or if a matching edge has two endpoints corresponding to extending the same point~$(x_1,y_1)$ in different directions, then we add a rectangle with opposite corners~$(x_1,y_1)$ and~$(n+1,n+1)$.
Note that the density of a point~$(x,y)$ in the constructed set of rectangles exactly counts the number of vertices corresponding to extending points in the rectangle bounded by~$(0,0)$ and~$(x,y)$ minus the number of matching edges between such vertices.
Thus, it is exactly the size of a maximum independent set in the subgraph that only contains vertices corresponding to extending points in this rectangle.
We next formalize this intuition.
We again restrict ourselves to the case where all legal directions are either~$\downarrow$ or~$\leftarrow$ as the other three cases are analogous.
For later use, we will also describe how to recover an optimal solution for a given point~$(x,y)$.

\begin{restatable}{lemma}{representation}
    \label{lem:representation}
    Given an instance~$(\mathcal{S},\{\delta_1,\delta_2,\ldots,\delta_n\},k)$ of \textsc{Runaway Point Escape} where~$\delta_i \subseteq \{\downarrow,\leftarrow\}$ for each~$i \in [n]$, we can construct in~$O(n \log n)$ time a set~$\mathcal{R}$ of~$O(n)$ rectangles in~$\bound = [0,n+1) \times [0,n+1)$ such that for each point~$(x,y)$ in~$\bound$, the density at~$(x,y)$ equals the maximum number of points in~$S_{x,y}$ that can be extended in legal directions without an intersection.
    After this preprocessing, we can output an optimal set of extensions for~$S_{x,y}$ in~$O(n)$ time for any given point~$(x,y)\in\bound$.
\end{restatable}

\begin{proof}
    Let~$p_i=(x_i,y_i)$ be the input points and let~$\delta_i$ be the set of legal directions for~$p_i$.
    We consider the bipartite graph~$G$ with a vertex~$d_i$ for each legal downward extension and a vertex~$\ell_i$ for each legal leftward extension.
    We join~$d_j$ and~$\ell_i$ if and only if~$x_j\le x_i$ and~$y_j\ge y_i$, that is, if and only if the two extensions intersect.
    This includes the edge~$\{d_i,\ell_i\}$ whenever both directions are legal for~$p_i$.
    Since all $x$-coordinates and all $y$-coordinates are unique, extensions in the same direction do not intersect, so the independent sets of~$G$ correspond exactly to feasible sets of extensions.

    We sweep the points from left to right and store the unmatched downward vertices encountered so far in a balanced search tree ordered by the (unique) $y$-coordinate of the point they represent.
    At~$p_i$, we first insert~$d_i$ if it exists.
    If~$\ell_i$ exists and the tree contains a vertex representing a point at height at least~$y_i$, then we match~$\ell_i$ to the vertex representing the smallest height at least~$y_i$ and remove that vertex from the tree.
    In particular, if both directions are legal for~$p_i$, then we match~$\ell_i$ to~$d_i$.
    If~$\ell_i$ exists and the tree contains no such vertex, then we leave~$\ell_i$ unmatched.
    The same holds for all vertices~$d_j$ that are still contained in the tree at the end of the algorithm.
    Sorting the points and computing the resulting matching~$M$ takes~$O(n\log n)$ time.

    To see that~$M$ is maximum, consider the leftward vertices in sweep order and assume inductively that a maximum matching~$M'$ agrees with the sweep on all earlier leftward vertices.
    If the sweep leaves~$\ell_i$ unmatched, then all its neighbors are already matched to earlier leftward vertices, so~$M'$ also leaves~$\ell_i$ unmatched.
    Otherwise, let~$d_j$ be the partner chosen for~$\ell_i$ and assume that~$\{d_j,\ell_i\}\notin M'$.
    If at most one of~$d_j$ and~$\ell_i$ is matched in~$M'$, then we can insert~$\{d_j,\ell_i\}$ and delete the conflicting edge (if such an edge exists in~$M'$) without decreasing the size of~$M'$ or changing an earlier choice.
    If both are matched, let~$\{d_p,\ell_i\},\{d_j,\ell_q\} \in M'$.
    Since~$M'$ agrees with all earlier choices, $\ell_q$ comes after~$\ell_i$ and~$d_p$ was available when the sweep chose~$d_j$.
    Hence, $x_p\le x_i<x_q$ and~$y_p\ge y_j\ge y_q$, so we can replace these two edges by~$\{d_j,\ell_i\}$ and~$\{d_p,\ell_q\}$.
    In either case, we obtain a maximum matching that also agrees with the sweep on~$\ell_i$, proving the claim.

    For each point~$(x,y)$ in~$\bound$, let~$G_{x,y}$ be the induced subgraph of~$G$ that contains vertices for legal extensions of points in~$S_{x,y}$.
    Let further~$M_{x,y}$ be the restriction of~$M$ to the graph~$G_{x,y}$.
    We next show for each point~$(x,y) \in \bound$ that~$M_{x,y}$ is a maximum matching in~$G_{x,y}$.
    By the argument above applied to the points~$p_i$ with~$x_i\le x$, the sweep computes a maximum matching on this prefix.
    This matching is precisely the restriction of~$M$ to the prefix, since the sweep makes the same choices there and every edge added afterwards has its leftward endpoint outside the prefix.
    Thus, removing vertices corresponding to points~$p_i$ with~$x_i>x$ keeps the restriction of~$M$ to that subgraph a maximum matching in that subgraph.
    We next show that the same happens when removing all points~$p_i$ with~$y_i > y$.
    To this end, we consider two applications of the sweep-line procedure above.
    The first is the algorithm as discussed above and the second ignores all points~$p_i$ with~$y_i > y$.
    We claim that in each step, the two procedures have the same unmatched downward vertices of height at most~$y$ in their trees.
    Note that no point~$p_i$ with~$y_i > y$ can insert or match such a vertex.
    At a point at or below~$y$, both sweeps make the same insertion, and a legal leftward extension chooses the same lowest eligible vertex whenever one is available at or below~$y$.
    If none is available for the second procedure, the first procedure may choose a vertex above~$y$, but neither sweep removes a vertex at or below~$y$.
    Thus, the claim follows by induction.
    It follows that the second procedure chooses exactly the edges of~$M_{x,y}$.
    Hence, the claim implies~$M_{x,y}$ is a maximum matching in~$G_{x,y}$.
    
    We next show how to compute the set~$\mathcal{R}$.
    Recall that this is the set of rectangles inside~$\mathcal{B}$ promised by the lemma such that the density at point~$(x,y) \in \bound$ with respect to the rectangles in~$\mathcal{R}$ equals the maximum number of points in~$S_{x,y}$ that can be extended in legal directions without an intersection.
    To this end, let~$N_{x,y}$ be the number of vertices of~$G_{x,y}$.
    By K\H{o}nig's theorem, the maximum independent set in~$G_{x,y}$ has size~$N_{x,y}-|M_{x,y}|$.
    For each~$p_i$, let~$Q_i=[x_i,n+1)\times[y_i,n+1)$, and note that~$(x,y)\in Q_i$ if and only if~$p_i\in S_{x,y}$.
    For each vertex corresponding to~$p_i$ that is left unmatched by~$M$, we add~$Q_i$ to~$\mathcal{R}$.
    A pair~$(d_j,\ell_i)$ with~$\{d_j,\ell_i\} \in M$ contributes one to~$N_{x,y}-|M_{x,y}|$ if at least one of~$p_j$ and~$p_i$ lies in~$S_{x,y}$ and zero otherwise.
    If~$i=j$, we therefore add~$Q_i$ to~$\mathcal{R}$.
    Otherwise, $x_j<x_i$ and~$y_j>y_i$.
    In this case, we add~$Q_j$ and~$[x_i,n+1)\times[y_i,y_j)$ to~$\mathcal{R}$.
    Note that the disjoint union of these two rectangles is precisely~$Q_i\cup Q_j$.
    Thus, the density at every~$(x,y)$ is exactly the desired maximum number of points in~$S_{x,y}$ that can be extended in legal directions without an intersection.
    The~$O(n)$ rectangles take~$O(n)$ time to construct once~$M$ is known.
    Since~$M$ can be computed in~$O(n \log n)$ time, this concludes the proof of the first part of the lemma.

    It remains to show how to reconstruct an optimal solution corresponding to a given point~$(x,y)$. 
    To this end, let~$f(a,b)$ denote the density at~$(a,b)$ for each point~${(a,b) \in \bound}$.
    Starting with~$(a,b)=(x,y)$, let~$p_i$ be the rightmost point in~$S_{a,b}$, stopping when this becomes empty.
    Since the $x$-coordinates are distinct integers, we have~$S_{x_i,b}=S_{a,b}$ and~${S_{x_i-1,b}=S_{a,b}\setminus\{p_i\}}$.
    If~$f(x_i,b)=f(x_i-1,b)$, then we can leave~$p_i$ unextended and continue with~$S_{x_i-1,b}$.
    Otherwise, every optimal solution for the current corner extends~$p_i$.
    If~$\downarrow\; \in\delta_i$, then we extend~$p_i$ downwards and continue with~$S_{x_i-1,b}$, since no extension of another point in the current corner can meet the vertical line through~$p_i$.
    If~$\downarrow\; \notin\delta_i$, then we extend~$p_i$ to the left, which is the only remaining possibility.
    This prevents every remaining point above~$p_i$ from being extended downwards, but we can take all legal leftward extensions of these points.
    We then continue with~$S_{x_i-1,y_i-1}$, as we only need to consider points~$p_j$ with~$x_j < x_i$ and~$y_j < y_i$.
    In each case, our choices together with an optimal solution for the smaller set give an optimal solution for the current set.

    During preprocessing, we keep the points in sorted $x$-order and store each rectangle with the point whose $x$-coordinate is its left boundary.
    Since all rectangles have integer left boundaries and right boundary~$x=n+1$, we have~$f(x_i,b)>f(x_i-1,b)$ if and only if a rectangle stored with~$p_i$ contains~$(x_i,b)$.
    For a given query~$(x,y)$, we scan the points from right to left, skipping points outside~$S_{x,y}$, and initially set~$b=y$.
    If~$y_i>b$, then a previously chosen leftward extension blocks the downward extension of~$p_i$, so we extend~$p_i$ to the left if this is legal and otherwise leave it unextended.
    In this case, we leave~$b$ unchanged.
    If~$y_i\le b$, then we apply the density comparison and the choices described above, setting~$b=y_i-1$ if we extend~$p_i$ to the left.
    Each point and each stored rectangle is inspected at most once, so reconstruction takes~$O(n)$ time after the~$O(n \log n)$-time procedure from the first step.
    This concludes the proof.
\end{proof}

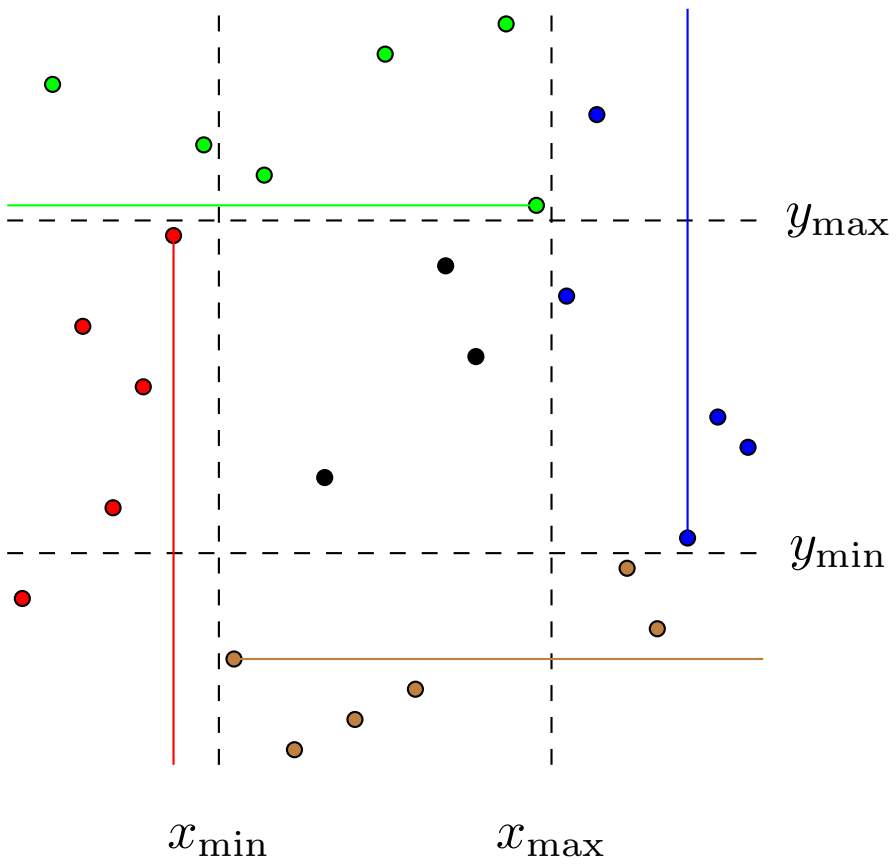
\begin{figure}[t]
    \centering
    \begin{tikzpicture}
        \draw[dashed] (-2.5,1.1) -- (2.5,1.1);
        \draw[dashed] (-2.5,-1.1) -- (2.5,-1.1);
        \draw[dashed] (1.1,-2.5) -- (1.1,2.5);
        \draw[dashed] (-1.1,-2.5) -- (-1.1,2.5);
        \node at(3,1.1) {$y_{\max}$};
        \node at(3,-1.1) {$y_{\min}$};
        \node at(1.1,-3) {$x_{\max}$};
        \node at(-1.1,-3) {$x_{\min}$};
        \foreach \i/\j/\c in {1/6/red,2/23/green,3/15/red,4/9/red,5/13/red,6/18/red,7/21/green,8/4/brown,9/20/green,10/1/brown,11/10/black,12/2/brown,13/24/green,14/3/brown,15/17/black,16/14/black,17/25/green,18/19/green,19/16/blue,20/22/blue,21/7/brown,22/5/brown,23/8/blue,24/12/blue,25/11/blue}
        {
            \node[circle,draw,inner sep=1pt,fill=\c] at(0.2*\i-2.6,0.2*\j-2.6) {};
        }
        \draw[green] (1,1.2) to (-2.5,1.2);
        \draw[brown] (-1,-1.8) to (2.5,-1.8);
        \draw[blue] (2,-1) to (2,2.5);
        \draw[red] (-1.4,1) to (-1.4,-2.5);
    \end{tikzpicture}
    \caption{An example of a counterclockwise solution. The extensions of the four points~$p_{\ell}$ (green), $p_b$ (red), $p_t$ (blue), and~$p_r$ (brown) are shown by colored lines. The color of each point represents which of the five sets contains it, where points in~$S_{x_{\min},y_{\max}}$ are colored red, points in~$P_{x_{\max},y_{\max}}$ are colored green, points in~$Q_{x_{\max},y_{\min}}$ are colored blue, points in~$R_{x_{\min},y_{\min}}$ are colored brown, and the remaining points are colored black. Black points cannot be extended at all and all other points can only be extended in one of at most two directions depending on the color while the four shown extensions remain extremal.}
    \label{fig:structure}
\end{figure}

We next describe the four possible structures an optimal solution for \textsc{Runaway Point Escape} can have.
The first case is that no segment of the solution intersects the vertical line $x=s$ for some noninteger~$s\in(0,n+1)$.
Thus, selected points to its left can only be extended to the left, top, or bottom, and selected points to its right can only be extended to the right, top, or bottom.
We call such solutions \emph{horizontally separated} as the extensions of the points in the two sets have disjoint~$x$-coordinates.
The second case is symmetric: no segment of the solution intersects the horizontal line~$y=s$ for some noninteger~$s\in(0,n+1)$.
We call such solutions \emph{vertically separated}.
For the third and fourth cases, we require two vertical and two horizontal lines (again not at integer coordinates).
Let~$x_{\min}$ and~$x_{\max}$ with~$x_{\min} < x_{\max}$ be the~$x$-coordinates of the two vertical lines and let~$y_{\min}$ and~$y_{\max}$ with~$y_{\min} < y_{\max}$ be the~$y$-coordinates of the two horizontal lines.
In the third case---which we call \emph{counterclockwise} solutions---all points in~$S_{x_{\min},y_{\max}}$ are only extended to the bottom or left, all points in~$P_{x_{\max},y_{\max}}$ are only extended to the top or left, all points in~$Q_{x_{\max},y_{\min}}$ are only extended to the top or right, all points in~$R_{x_{\min},y_{\min}}$ are only extended to the bottom or right, and no other points are extended.
See \cref{fig:structure} for an illustration.
We call the symmetric fourth type of solutions \emph{clockwise}.
We next prove that these four cases are indeed exhaustive.
We mention in passing that this proof closely follows a similar observation for \textsc{Rectangle Escape} by Agrawal, Ashok, Bentert, Jana, Sahu, Saurabh, and Singanporia~\cite{AAB+26}.

\begin{restatable}{lemma}{structure}
    \label{lem:structure}
    Any solution to an instance of \textsc{Runaway Point Escape} is horizontally separated, vertically separated, counterclockwise or clockwise.
\end{restatable}

\begin{proof}
    Consider any fixed solution to an instance of \textsc{Runaway Point Escape}.
    We consider several cases.
    If the solution is horizontally separated and/or vertically separated, we do not need to show anything.
    So assume that this is not the case.
    Note that in particular, the solution has to extend at least one point in each of the four directions.
    Let~$x_r$ be the minimum~$x$-coordinate of a point extended to the right in the fixed solution and let~$p_r=(x_r,y_r)$ be that extended point.
    Similarly, let~$x_{\ell}$ be the maximum~$x$-coordinate of any point~$p_{\ell}=(x_{\ell},y_{\ell})$ extended to the left in the solution, $y_t$ be the minimum~$y$-coordinate of any point~$p_t = (x_t,y_t)$ extended to the top, and~$y_b$ be the maximum~$y$-coordinate of any point~$p_b = (x_b,y_b)$ extended to the bottom.
    Note that~$x_{r} < x_{\ell}$ as otherwise the solution is horizontally separated and~$y_t < y_b$ as otherwise the solution is vertically separated.
    Since all~$x$-coordinates are unique, it holds that~$x_t < x_r$ or~$x_t > x_r$.
    We will show that if~$x_t > x_r$, then the solution must be counterclockwise.
    A similar argument also shows that in the other case the solution must be clockwise, but as the proof is completely analogous, we omit it here.
    So assume that~$x_t > x_r$.
    Since~$p_r$ is extended to the right in the solution, in order for~$p_t$ to be extended to the top, without creating an intersection, it must hold that~$y_t > y_r$.
    Similarly, it must hold that~$x_{b} < x_r$ in order for the extension of~$p_r$ and~$p_b$ to not intersect.
    By the same argument, we get~$y_{\ell} > y_b$ and~$x_t > x_{\ell}$.
    We now define~$x_{\min}=x_r-\tfrac12$, $x_{\max}=x_\ell+\tfrac12$, $y_{\min}=y_t-\tfrac12$, and~$y_{\max}=y_b+\tfrac12$.
    We will show that the four lines with these~$x$- and~$y$-coordinates define a counterclockwise solution.
    Since the input coordinates are all integers, none of these lines lie at integer coordinates.
    Now consider a point~$p_i=(x_i,y_i)$ in~$S_{x_{\min},y_{\max}}$.
    Note that~$x_i < x_r$ and hence~$p_i$ is not extended to the right in the fixed solution.
    The point~$p_i$ can also not be extended to the top without intersecting the extension of~$p_{\ell}$.
    Hence, all points in~$S_{x_{\min},y_{\max}}$ are only extended to the bottom or the left.
    The arguments for the other three sets are completely analogous.
    Finally, consider any point not contained in any of the four sets.
    All these points lie inside the rectangle bounded by the opposite corners~$(x_{\min},y_{\min})$ and~$(x_{\max},y_{\max})$.
    These points cannot be extended to the top because of~$p_\ell$.
    They cannot be extended to the left due to~$p_b$, not to the bottom due to~$p_r$, and not to the right due to~$p_t$.
    Thus, they cannot be extended at all and the solution is counterclockwise.
    This concludes the proof.
\end{proof}

The next goal is to design an~$O(n \log n)$-time algorithm that finds an optimal horizontally separated solution.
Afterwards, we show how to find an optimal counterclockwise solution in~$O(\frac{n^2 \poly(\log \log n)}{\log^2 n})$ time.
The algorithms for vertically separated and clockwise solutions are then analogous.
For finding an optimal horizontally separated solution, we first solve the following subproblem.
Given an integer~$j \in [n] \cup \{0\}$, what is the maximum number~$T[j]$ of points among the first~$j$ points when sorted by their~$x$-coordinates that can be extended to a direction in~$\delta_i \cap \{\downarrow,\leftarrow,\uparrow\}$?
We then use the same algorithm to solve the symmetric instance where we ask the question for the last~$j$ points in the same order and directions in~$\delta_i \cap \{\downarrow,\rightarrow,\uparrow\}$.
Let~$T'[j]$ be the corresponding optimum.
The optimal solution for a horizontally separated solution is then~$\max_{j \in [n] \cup \{0\}} T[j] + T'[n-j]$.
In order to compute these partial solutions, we use a simple dynamic programming approach.
Let~$p_i=(x_i,y_i)$ be the~$i$th point when sorted by~$x$-coordinates.
The recurrence equation we then use is~$T[0] = 0$ and~$T[i] = \max(T[i-1]+a,s_1+s_2+b)$, where~$a$ is one if~$\delta_i \cap \{\uparrow,\downarrow\} \neq \emptyset$ and~$0$ otherwise, $b$ is one if~$\leftarrow\; \in \delta_i$ and $-\infty$ otherwise, and~$s_1$ and~$s_2$ are the maximum number of points in the closed rectangles bounded by opposite corners~$(0,0)$ and~$(x_i-1,y_i-1)$ and by~$(0,y_i+1)$ and~$(x_i-1,n+1)$ that can be extended in legal directions left/down respectively left/up without intersection.
In order to compute~$s_1$ and~$s_2$ for all~$i$ in overall~\(O(n\log n)\) time, we use a sweep-line approach based on~\cref{lem:representation}.

\begin{restatable}{proposition}{separated}
    \label{prop:separated}
    Given a set of~$n$ points with unique integer~$x$- and~$y$-coordinates in~$[n]$ and each equipped with a set of legal directions, one can compute in~$O(n \log n)$ time a maximum set of pairwise non-intersecting legal extensions among all horizontally separated solutions.
\end{restatable}

\begin{proof}
    Let~$p_i=(x_i,y_i)$ be the input points and let~$\delta_i$ be the set of legal directions for~$p_i$.
    We sort the points by their~$x$-coordinates and assume in the following that~$x_i = i$.
    Note that these values can be sorted in~$O(n)$ time using bucket sort.
    For each~$i\in[n]\cup\{0\}$, let~$T[i]$ be the maximum number of points among~$p_1,\ldots,p_i$ that can be extended to the left, top, or bottom in legal directions without an intersection.
    Similarly, let~$T'[j]$ be the maximum number of the last~$j$ points that can be extended to the right, top, or bottom in legal directions without an intersection.
    In a horizontally separated solution, we may take the separating line to be~$x=i+\tfrac12$ for some~$0\le i\le n$.
    No point to its left is extended to the right and no point to its right is extended to the left, so at most~$T[i]+T'[n-i]$ points are extended.
    In the other direction, optimal solutions for these two entries can be combined, since their extensions stay on opposite sides of the line.
    Thus, the desired optimum is~$\max_{0\le i\le n}\{T[i]+T'[n-i]\}$.

    We next show how to compute~$T[i]$ for each~$i \in [n] \cup \{0\}$ in overall~$O(n \log n)$ time.
    The argument for~$T'$ is analogous.
    We set~$T[0]=0$ and compute the remaining entries in increasing order of~$i$.
    For a fixed~$i$, let~$s_1$ be the maximum number of points~$p_j$ with~$j<i$ and~$y_j<y_i$ that can be extended downwards or to the left in legal directions without an intersection.
    Analogously, let~$s_2$ be the maximum number of points~$p_j$ with~$j<i$ and~$y_j>y_i$ using upward or leftward extensions.
    Let~$a$ be one if~$\delta_i\cap\{\uparrow,\downarrow\}\ne\emptyset$ and zero otherwise, and let~$b$ be one if~$\leftarrow\in\delta_i$ and~$-\infty$ otherwise.
    We use the recurrence~$T[i]=\max\{T[i-1]+a,\;s_1+s_2+b\}$.
    To see that this is correct, first assume that~$p_i$ is not extended to the left.
    At most~$T[i-1]$ earlier points can then be extended, and every solution attaining this bound leaves the vertical line through~$p_i$ free, so the optimum in this case is~$T[i-1]+a$.
    Now assume that~$p_i$ is extended to the left.
    Its extension prevents any earlier point below~$p_i$ from being extended upwards and any earlier point above~$p_i$ from being extended downwards.
    Thus, any solution in which~$p_i$ is extended to the left has size at most~$s_1+s_2+1$.
    To see that this bound is attained, consider optimal solutions corresponding to~$s_1$ and~$s_2$.
    Note that these solutions stay strictly below and strictly above the extension of~$p_i$, respectively, so both can be combined with it.
    This gives exactly~$s_1+s_2+1$ extensions when~$\leftarrow\in\delta_i$ and proves the recurrence.

    To compute~$s_1$ for all~$i$ at once, we restrict each point to its legal directions in~$\{\downarrow,\leftarrow\}$ and apply \cref{lem:representation}.
    In~$O(n\log n)$ time, this gives a family of~$O(n)$ rectangles whose density at a point~$(x',y')$ equals the optimum for the points with~$x$-coordinate at most~$x'$ and~$y$-coordinate at most~$y'$.
    Thus, the value of~$s_1$ for~$T[i]$ is the density at~$(x_i-1,y_i-1)$.
    We then run a sweep-line from left to right.
    We use a segment tree to represent the rectangles that intersect the sweep line.
    Whenever a new rectangle~$R = [a,b) \times [c,d)$ starts intersecting the sweep line (at position~$a$), we add one on the tree nodes corresponding to the half-open $y$-interval~$[c,d)$.
    When~$R$ stops intersecting the sweep line (at position~$b$), we subtract one on the same interval.
    If a point~$(x_i-1,y_i-1)$ for which we would like to precompute~$s_1$ touches the sweep line, then we simply read the value at height~$y_i-1$ (after processing all rectangle updates at~$x_i-1$).
    There are~$O(n)$ updates and queries, each taking~$O(\log n)$ time, so all values~$s_1$ can be computed in overall~$O(n\log n)$ time.
    The argument for computing all values~$s_2$ is symmetric and hence omitted.
    Once these values are precomputed, we can fill~$T$ in~$O(n)$ time.
    
    Finally, we store for each entry which term attained the maximum and choose an index~$i$ maximizing~$T[i]+T'[n-i]$.
    We trace back from these two entries separately, stopping if we reach entry~$T[0]$ (respectively~$T'[0]$).
    If the first term was chosen, we record a legal vertical extension of the current point if one exists and continue with the preceding entry.
    If the second term was chosen, we record the horizontal extension of the current point, to the left for~$T$ and to the right for~$T'$, and use \cref{lem:representation} to recover optimal solutions corresponding to~$s_1$ and~$s_2$.
    The horizontal extension of the current point and the two recovered solutions attain the value of the current entry, so we stop the traceback for this table.
    This completes the reconstruction of solutions for~$T[i]$ and by doing the same for~$T'[n-i]$, we recover a maximum solution by at most four calls to \cref{lem:representation}.
    The preprocessing and the reconstruction each take~$O(n\log n)$ time in total, and filling the two tables and choosing the separating line take~$O(n)$ additional time.
    Thus, the entire algorithm runs in~$O(n \log n)$ time.
    This concludes the proof.
\end{proof}

Next, we show how to find an optimal counterclockwise solution.
Here, the main idea is to combine the four representations for two adjacent directions each as computed by \cref{lem:representation} into a single 4-dimensional structure.
Then, we use the algorithm by Chan~\cite{Chan13} to find a point of maximum density.
This point then encodes the four values~$x_{\min},x_{\max},y_{\min}$, and~$y_{\max}$ corresponding to an optimal solution.
With these four values, we can then apply \cref{lem:representation} to compute the optimal solutions for the four corresponding instances of \textsc{Runaway Point Escape}.
One detail to mention here is that the values returned by the algorithm by Chan do not necessarily satisfy~$x_{\min} < x_{\max}$ and~$y_{\min} < y_{\max}$.
We resolve this issue by adding pairs of rectangles such that every valid choice of cuts hits one rectangle from every pair and every maximum-density point encodes a valid choice of cuts.

\begin{restatable}{proposition}{clockwise}
    \label{prop:clockwise}
        Given a set of~$n$ points with unique integer~$x$- and~$y$-coordinates in~$[n]$ and each equipped with a set of legal directions, one can compute in~$O(\frac{n^2 \poly(\log \log n)}{\log^2 n})$ time a maximum set of pairwise non-intersecting legal extensions among all counterclockwise solutions.
\end{restatable}

\begin{proof}
    Let~$p_i=(x_i,y_i)$ be the input points and let~$\delta_i$ be the set of legal directions for~$p_i$.
    Since the input coordinates are integers, we can pick the four values~$x_{\min}=a+\tfrac13$, $x_{\max}=b+\tfrac23$, $y_{\min}=c+\tfrac13$, and~$y_{\max}=d+\tfrac23$ for some integers~$a,b,c,d\in\{0,\ldots,n\}$.
    With this choice, we have~$x_{\min} < x_{\max}$ and~$y_{\min} < y_{\max}$ if and only if~$a \leq b$ and~$c \leq d$.
    For each of the four possible choices of two adjacent directions, we restrict each~$\delta_i$ to these two directions and apply \cref{lem:representation}.
    For each rectangle returned by any of the four calls of \cref{lem:representation}, we add the four-dimensional hyperrectangle whose integer points are precisely the tuples~${(a,b,c,d)}$ with~${0 \leq a,b,c,d \leq n}$ for which the corresponding query point lies in that rectangle.
    As an example, if a rectangle containing the integer~$x$-coordinates~$x_1,x_1+1,\ldots,x_2$ and the integer~$y$-coordinates~$y_1,y_1+1,\ldots,y_2$ is returned by the call with directions~$\downarrow$ and~$\leftarrow$, then we add the hyperrectangle~$[x_1,x_2+1) \times [0,n+1) \times [0,n+1) \times [y_1,y_2+1)$
    since we are interested in integer points where~$x_1 \leq a < x_2 + 1$ (corresponding to the value~$x_{\min}$) and~$y_1 \leq d < y_2 + 1$ (corresponding to the value~$y_{\max}$).
    If the considered directions were instead~$\uparrow$ and~$\rightarrow$, then we would add the hyperrectangle~$[0,n+1) \times [x_1,x_2+1) \times [y_1,y_2+1) \times [0,n+1)$ as we are interested in the values~$b$ (corresponding to~$x_{\max}$) and~$c$ (corresponding to~$y_{\min}$).
    
    Let~$F(a,b,c,d)$ be the density at~$(a,b,c,d)$ in the resulting family of hyperrectangles.
    Note that by construction, this corresponds exactly to the sum of the densities at the four corresponding query points for the set of 2-dimensional rectangles returned by the respective calls of \cref{lem:representation}.
    If~$a\le b$ and~$c\le d$, then the four sets~$S_{a,d},P_{b,d},Q_{b,c}$, and~$R_{a,c}$ are disjoint and every indicated extension stays strictly on its own side of the two cuts bounding its corner.
    Thus, optimal solutions for the four corners can be combined without an intersection.
    In the other direction, every counterclockwise solution for these cuts extends points only in the respective directions, so its size is at most~$F(a,b,c,d)$.
    Hence, the optimum for these cuts is exactly~$F(a,b,c,d)$.

    We next ensure that an integer point~$(a,b,c,d) \in [0,n+1) \times [0,n+1) \times [0,n+1) \times [0,n+1)$ of maximum density satisfies~$x_{\min}< x_{\max}$ and~$y_{\min} < y_{\max}$.
    For each~$j\in[n]$, we add two copies of the rectangle defined by~$a<j$ and two copies of the rectangle defined by~$a\ge j$ and~$b\ge j$, leaving all other coordinates unrestricted in~$[0,n+1)$.
    A tuple is contained in exactly two of these four rectangles unless~$b<j\le a$, in which case it is contained in none.
    We do the same for~$c$ and~$d$.
    Note that each tuple with~$a\le b$ and~$c\le d$ receives the same additional density of~$4n$.

    Now assume that~$a>b$ and consider decreasing~$a$ by one.
    This increases the additional density by two, since the two hyperrectangles for~$j=a$ defined by the first condition are now gained and the contribution for every other~$j$ is unchanged.
    There is at most one rectangle that contains the point~$(a,b,c,d)$ but not the point~$(a-1,b,c,d)$ and this rectangle was added for the instance where the allowed directions are downwards and to the left.
    Hence, $F$ decreases by at most one and the total density strictly increases.
    If~$c>d$, then decreasing~$c$ by one again increases the additional density by two and reduces~$F$ by at most one.
    This can happen for a rectangle corresponding to the two legal directions~$\rightarrow$ and~$\downarrow$.
    We mention that there can also be a rectangle for the instance where the legal directions are~$\rightarrow$ and~$\uparrow$ that contains~$(a,b,c,d)$ but not~$(a,b,c-1,d)$ but in this case, there is also a rectangle for that instance that contains~$(a,b,c-1,d)$ but not~$(a,b,c,d)$ and these two rectangles correspond to the same matching edge.
    Hence, every integer tuple of maximum density satisfies~$a \leq b$ and~$c \leq d$.
    Among all integer tuples satisfying these inequalities, maximizing the total density is equivalent to maximizing~$F(a,b,c,d)$.
    
    We can now use the algorithm by Chan~\cite{Chan13} to find a point of maximum density among the resulting~$O(n)$ four-dimensional hyperrectangles.
    This takes~$O(\frac{n^2\poly(\log\log n)}{\log^2 n})$ time assuming the word RAM model with word size at least~$\log n$ as assumed by Chan.
    We then round down each coordinate of the maximum-density point to the next closest integer.
    Note that this does not reduce the density as the lower left corner of each rectangle is contained in the rectangle and all considered rectangles have integer corner coordinates.
    We then use \cref{lem:representation} to recover an optimal solution at each of the four corresponding query points.
    The union of these four solutions is a maximum counterclockwise solution.
    Constructing the four representations and recovering the four solutions take~$O(n\log n)$ time in total, and constructing the hyperrectangles from the representations takes~$O(n)$ additional time.
    Thus, the entire algorithm runs in~$O(\frac{n^2\poly(\log\log n)}{\log^2 n})$ time, concluding the proof.
\end{proof}

As a direct consequence of \cref{lem:structure,prop:separated,prop:clockwise}, we get an algorithm for \textsc{Runaway Point Escape} running in~$O(\frac{n^2 \poly(\log \log n)}{\log^2 n})$ time.

\begin{restatable}{theorem}{points}
    \label{thm:points}
    \textsc{Runaway Point Escape} can be solved in~$O(\frac{n^2 \poly(\log \log n)}{\log^2 n})$ time. The algorithm can also output a set of~$k$ points together with legal extension directions for each of these points that form a solution whenever the instance is a yes-instance.
\end{restatable}

\begin{proof}
    By \cref{lem:structure}, it suffices to compute the optimal horizontally separated solution, the optimal vertically separated solution, the optimal counterclockwise solution, and the optimal clockwise solution and return the largest among them.
    We use \cref{prop:separated} to compute the optimal horizontally separated solution.
    By rotating the instance by 90 degrees, the same algorithm can also find an optimal vertically separated solution.
    We then use \cref{prop:clockwise} to compute the optimal counterclockwise solution.
    By mirroring the instance in the~$x$-direction, the same algorithm can also be used to find an optimal clockwise solution.
    If the largest solution has size less than~$k$, we return ``no''.
    Both propositions also allow us to return an actual solution, so if the answer is ``yes'', we can return any~$k$ of its extensions.
    Hence, it only remains to analyze the running time.
    Rotating and mirroring the instance take~$O(n)$ time, two applications of \cref{prop:separated} take~$O(n \log n)$ time, and two applications of \cref{prop:clockwise} take~$O(\frac{n^2 \poly(\log \log n)}{\log^2 n})$ time.
    Thus, the overall running time is in~$O(\frac{n^2 \poly(\log \log n)}{\log^2 n})$.
\end{proof}

We mention in passing that the algorithm behind \cref{thm:points} can also be modified for the problem variant studied by Palios~\cite{Palios97} where coordinates of points are not necessarily distinct and unextended points can be ignored (and all four directions are legal for each point).
We first deal with the difference about how unextended points are handled.
In each column, we allow only the topmost point to be extended to the top and only the bottommost point to be extended towards the bottom.
Similarly, in each row, we allow only the leftmost point to be extended to the left and only the rightmost point to be extended towards the right.
These restrictions preserve the optimum: if a different point~$p_j$ in a column or row is extended to the respective direction, then the outermost point~$p_i$ cannot be extended in any direction as the line segments of these two points would intersect in~$p_i$.
We can then replace the extension of~$p_j$ in the chosen direction by extending~$p_i$ in that direction.
Next, we deal with points that share an~$x$- or~$y$-coordinate.
Here, we simply order all points by their~$x$-coordinate and by their~$y$-coordinate where we break ties arbitrarily and replace the~$x$-/$y$-coordinate of each point by the position of that point in the respective ordering.
It remains to argue that the two instances are equivalent.
Note that no two points have the same~$x$- and~$y$-coordinate as we can only extend one of these points so removing one is safe.
Now, consider two points that have the same~$x$-value.
By the first step of the reduction, the lower one cannot be extended to the top and the higher one cannot be extended to the bottom.
Thus, any vertical extension does not intersect with the other.
If both of them are extended horizontally, then the order in which their~$x$-coordinate tie is broken does not matter.
The same argument applies to ties in the~$y$-coordinate, so the two instances are equivalent.
Since the transformation can be computed in~$O(n \log n)$ time, \cref{thm:points} can also be used to solve the problem variant studied by Palios in~$O(\frac{n^2 \poly(\log \log n)}{\log^2 n})$ time.

Finally, we are in a position to prove \cref{thm:disjoint}.
The proof simply implements the reduction from \textsc{Disjoint Runaway Rectangle Escape} to \textsc{Runaway Point Escape} from the beginning of this section and then solves the reduced instance using \cref{thm:points}.

\disjoint*

\begin{proof}
    Let~$(\mathcal{S}=\{R_1,R_2,\ldots,R_n\},k)$ be an instance of \textsc{Disjoint Runaway Rectangle Escape}.
    We first test in~$O(n\log n)$ time whether two input rectangles intersect using the algorithm by Alt and Scharf~\cite{AltScharf2010}.
    If the input density is at least two, then we return ``no''.
    Otherwise, we compute all sets~$\delta_i$ of legal directions for each rectangle~$R_i$ in overall~$O(n \log n)$ time using the algorithm by Yan, Chung, Chen~\cite{DBLP:conf/glvlsi/YanCC12}.
    We next pick a point inside each rectangle~$R_i$ as a representative.
    In the high-level overview at the start of the section, we chose this point at random such that all~$x$- and~$y$-coordinates are unique.
    In order for the reduction to be deterministic, we always pick the lower-left corner~$(x_i^\ell,y_i^b)$.
    Note that these points may share an~$x$- or $y$-coordinate but these points are pairwise distinct as no two rectangles~$R_i$ and~$R_j$ intersect.
    We then sort all points by their~$x$-coordinate in non-decreasing order.
    Whenever there is a tie, we use the value~$y_i^b$ as a tie-breaker.
    Let $x_i\in[n]$ be the position of $R_i$ in this ordering, that is, $R_i$ is the $x_i$-th rectangle in the ordering.
    We do the same for all~$y$-coordinates where we use~$x_i^\ell$ as a tie breaker.
    Let~$y_1,y_2,\ldots,y_n$ be the corresponding indices.
    Then, we construct an instance~$(\mathcal{S}'=\{p_1,p_2,\ldots,p_n\},\{\delta_1,\delta_2,\ldots,\delta_n\},k)$ of \textsc{Runaway Point Escape} by setting~$p_i=(x_i,y_i)$.
    Note that the value of~$k$ is simply copied from the input instance of \textsc{Disjoint Runaway Rectangle Escape} and that the sets~$\delta_i$ of legal directions are as computed before.
    See \cref{fig:reduction} for an example of the reduction.
    \begin{figure}
        \centering
        \begin{tikzpicture}
            \node[rectangle,draw=violet,thick,minimum width=5cm, minimum height=5cm] at(.2,0) {};
            \node[rectangle,draw=black,thick,minimum width=.75cm, minimum height=.75cm] at(0,0) {};
            \node[rectangle,draw=green,thick,minimum width=.75cm, minimum height=1.5cm] at(-1,1) {};
            \node[rectangle,draw=red,thick,minimum width=.75cm, minimum height=.75cm] at(-.5,-1) {};
            \node[rectangle,draw=blue,thick,minimum width=1.5cm, minimum height=.75cm] at(1,1) {};
            \node[rectangle,draw=brown,thick,minimum width=1.3cm, minimum height=1.3cm] at(1.3,-1) {};

            \node[rectangle,draw=violet,thick,minimum width=5cm, minimum height=5cm] at(8,0) {};
            \node[circle,draw,fill=green,inner sep=1pt] at(6,1) (g) {};
            \node[circle,draw,fill=red,inner sep=1pt] at(7,-1) (r) {};
            \node[circle,draw,fill=black,inner sep=1pt] at(8,0) (b) {};
            \node[circle,draw,fill=blue,inner sep=1pt] at(9,2) (bl) {};
            \node[circle,draw,fill=brown,inner sep=1pt] at(10,-2) (br) {};

            \draw[->,green,thick] (g) to (5.5,1);
            \draw[->,green,thick] (g) to (6,1.5);
            \draw[->,red,thick] (r) to (6.5,-1);
            \draw[->,red,thick] (r) to (7,-1.5);
            \draw[->,blue,thick] (bl) to (9.5,2);
            \draw[->,blue,thick] (bl) to (9,2.5);
            \draw[->,brown,thick] (br) to (10.5,-2);
            \draw[->,brown,thick] (br) to (10,-2.5);
        \end{tikzpicture}
        \caption{An example instance of \textsc{Disjoint Runaway Rectangle Escape} on the left side (where the purple rectangle represents~$\bound$). The right side shows the equivalent instance of \textsc{Runaway Point Escape}, where the legal directions are displayed by arrows and each point represents the rectangle of the same color in the instance on the left.}
        \label{fig:reduction}
    \end{figure}
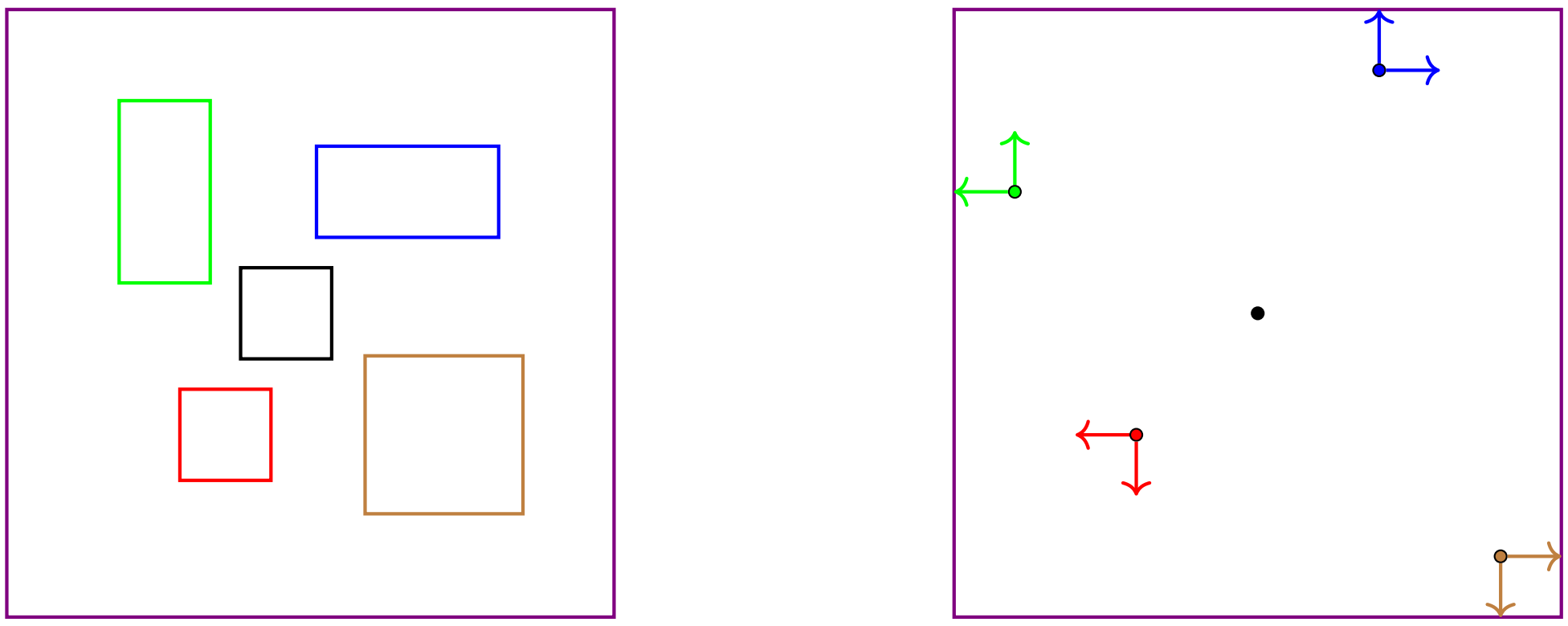
    Since the reduction can be computed in~$O(n \log n)$ time, the resulting instance has~$n$ points by construction, and \textsc{Runaway Point Escape} can be solved in~$O(\frac{n^2 \poly(\log \log n)}{\log^2 n})$ time by \cref{thm:points}, it only remains to show that~$k$ points in the constructed instance can be extended in legal directions without causing an intersection if and only if the corresponding rectangles can be extended in the same direction without creating a point of density two.

    First assume that there is a solution for the input instance of \textsc{Disjoint Runaway Rectangle Escape}.
    If a rectangle~$R_i$ is extended in a direction~$\delta$ in the solution, then clearly~$\delta \in \delta_i$.
    Now assume towards a contradiction that two point extensions cause an intersection.
    Then, one of the two points is extended in a horizontal direction and the other is extended in a vertical direction.
    Assume without loss of generality that~$R_i$ is extended downwards and~$R_j$ is extended to the left in the solution.
    Since $R_i^{\downarrow}$ and $R_j^{\leftarrow}$ do not overlap, we have~$x_j^r\le x_i^\ell$ or~$y_i^t\le y_j^b$.
    In the first case, $x_j^\ell<x_j^r\le x_i^\ell$ implies~$x_j<x_i$.
    In the second case, $y_i^b<y_i^t\le y_j^b$ implies $y_i<y_j$.
    In either case, the downward extension of~$p_i$ and the leftward extension of~$p_j$ do not intersect, a contradiction.
    
    In the other direction, assume that there is a solution for the constructed instance of \textsc{Runaway Point Escape}.
    It remains to show that extending each rectangle~$R_i$ in direction~$\delta^i$ whenever point~$p_i$ is extended in direction~$\delta^i \in \delta_i$ yields a solution for the original instance.
    Note that both solutions extend exactly~$k$ rectangles/points.
    Now assume towards a contradiction that two extended rectangles~$R_i^{\delta^i}$ and~$R_j^{\delta^j}$ overlap.
    We consider two cases: either~$\delta^i$ and~$\delta^j$ are both horizontal or both vertical directions, or one is a horizontal direction and the other is a vertical direction.
    In the former case, note that since~$\delta^i \in \delta_i$ and~$\delta^j \in \delta_j$ it holds that~$R_i^{\delta^i}$ and~$R_j^{\delta^j}$ cannot overlap as shown next.
    If two horizontal extensions intersect, their respective~$y$-projections must overlap.
    In particular, the extension of one of the rectangles must intersect the other input rectangle, a contradiction to~$\delta^i$ and~$\delta^j$ both being legal directions.
    Hence, it remains to consider the second case.
    Assume without loss of generality that~$\delta^i =\; \downarrow$ and~$\delta^j =\; \leftarrow$ as the other cases are analogous.
    Let $(u,v)$ be a point in the intersection of the two extended rectangles.
    Since the two extended points do not overlap, it holds that~$x_i > x_j$ or~$y_i < y_j$ (or both).
    If~$x_i>x_j$, then~$x_j^\ell\le x_i^\ell\le u<x_j^r$.
    Since~$v\in[y_j^b,y_j^t)$, the point $(u,v)$ lies in the original rectangle~$R_j$, contradicting the fact that~$\downarrow\; \in \delta_i$.
    Similarly, if~$y_i<y_j$, then~$y_i^b\le y_j^b\le v<y_i^t$.
    Since $u\in[x_i^\ell,x_i^r)$, the point $(u,v)$ lies in the original rectangle~$R_i$, a final contradiction.
    This concludes the proof.
\end{proof}

\section{Conclusion}
We studied \textsc{Runaway Rectangle Escape} as introduced by Basu Roy, Govindarajan, Misra, and Shetty~\cite{DBLP:conf/cccg/RoyGMS14}.
We resolved their main open problem by showing fixed-parameter tractability for the number~$k$ of rectangles to be extended for any constant~$d$ even when the input density is~$d$.
Our algorithm runs in~$(d+1)^{O(d^2k^8)} n^{O(d)}d\log (d+1)$ time.
We also studied the variant where~$d$ is not a constant.
Here, we showed that we may assume that~$d < k$ which shows that the algorithm by Basu Roy, Govindarajan, Misra, and Shetty also shows fixed-parameter tractability in this setting when the input density is at most~$d-1$.
However, when the input density is~$d$ and~$d$ is not a constant, then it is W[1]-hard with respect to~$k$ to decide which rectangles to extend, even if all selected rectangles have to be extended to one direction (say to the bottom).
As a curious consequence, we observe that assuming either~$d$ to be a constant or the input density to be at most~$d-1$ (or both) results in fixed-parameter tractability while not assuming either turns the problem W[1]-hard.

Finally, it is known that \textsc{Runaway Rectangle Escape} (or even \textsc{Rectangle Escape}) is NP-hard for each~$d \geq 2$~\cite{AhmadinejadAEYZ17}.
We developed an~$O(\frac{n^2 \poly(\log \log n)}{\log^2 n})$-time algorithm for the case~$d=1$, improving upon the algorithm by Shahmohammadi, Sharif-Zadeh, and Zarrabi-Zadeh~\cite{ShahmohammadiSZ16}.
When all rectangles must escape, $\Theta(n\log n)$ time is both necessary and sufficient in the real-RAM model~\cite{AAB+26}.
We leave it as an open problem whether the running time for the case~$k < n$ (and~$d=1$) can be improved to~$O(n^{2-\varepsilon})$ for some fixed~$\varepsilon > 0$ or even to~$O(n \log n)$.

\paragraph*{Acknowledgments}
This project started at an AKT-research retreat organized by the group ``Algorithm Engineering'' at Friedrich-Schiller-Universität Jena in July 2026.
MB was supported by the German Research Foundation (DFG), SPP 2378: ReNO-2 (project number 511099228). SW was supported by the project COALESCE that has received funding from the European Research Council (ERC), grant agreement No 853234.

\paragraph*{AI Statement.}
The authors developed an initial FPT algorithm for the parameter~$k$ as well as a polynomial-time algorithm for~$d=1$ without AI assistance.
\mbox{ChatGPT-6 Astra} developed the W[1]-hardness result (\cref{thm:hardness}).
It was also used to proofread the manuscript, to search the literature and to help with exposition.
While proofreading, the generative AI system found a small inconsistency in the description of the FPT algorithm and helped resolve it leading to \cref{thm:fpt}.
In searching the literature, it pointed the authors to existing work on \textsc{Disjoint Runaway Rectangle Escape} .
It also found the result by Palios and used it to develop an improved~$O(n^2 \log n)$-time algorithm for \textsc{Disjoint Runaway Rectangle Escape}.
Further conversation with \mbox{ChatGPT-6 Astra} then led to the~$o(n^2)$-time algorithm presented in this work (\cref{thm:disjoint}).
Claude Opus 5.5 is used to draw figures for the reduction proof of W[1]-hardness.
The authors verified all claims by the generative AI system and completely rewrote the proofs it produced.
They take full responsibility for the content and the writing of this work.

\bibliographystyle{plain}
\bibliography{bib}

\appendix
\clearpage
\section{Detailed Figures of the Gadgets}\label{app:figures}
\begin{figure}[htbp]
	\centering
	\begin{subfigure}{\textwidth}
		\centering
		\includegraphics[page=1]{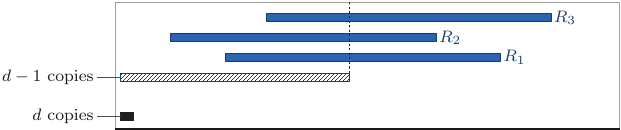}
		\caption{The instance: the rectangles $R_1,R_2,R_3$ of one class, the hatched class blocker ($d-1$ copies), and the corner blocker ($d$ copies); $k=d+1$.}
		\label{fig:selection-a}
	\end{subfigure}
	
	\medskip
	\begin{subfigure}{\textwidth}
		\centering
		\includegraphics[page=2]{figs/rep-gadgets}
		\caption{Extending a copy of the class blocker invokes a conflict at the corner blocker.}
		\label{fig:selection-b}
	\end{subfigure}
	
	\medskip
	\begin{subfigure}{\textwidth}
		\centering
		\includegraphics[page=3]{figs/rep-gadgets}
		\caption{A solution: extending only one $R_i$ and the $d$ copies of the corner blocker extends
			$k=d+1$ rectangles. The endpoint of the class blocker is covered exactly $d$ times.}
		\label{fig:selection-c}
	\end{subfigure}
	
	\medskip
	\begin{subfigure}{\textwidth}
		\centering
		\includegraphics[page=4]{figs/rep-gadgets}
		\caption{Extending $R_1$ and $R_3$ covers a point $p$ in the red region exactly $d+1$ times.}
		\label{fig:selection-d}
	\end{subfigure}
	\caption{The selection gadget on an instance with one class. Extended rectangles are outlined,
		and their extensions are shaded. The conflict region is marked in red.}
	\label{fig:selection}
\end{figure}

\begin{figure}[tbp]
	\centering
	\begin{subfigure}{\textwidth}
		\centering
		\includegraphics[page=5]{figs/rep-gadgets}
		\caption{The instance with values $u_i=v_i=i$ and $k=2d+1$. The numbers below the rectangle indicate relative $x$-coordinates of relevant endpoints ignoring the common offset.}
		\label{fig:endpoint-a}
	\end{subfigure}
	
	\medskip
	\begin{subfigure}{\textwidth}
		\centering
		\includegraphics[page=6]{figs/rep-gadgets}
		\caption{The selection of $U_2$ and $V_2$ is a solution, as $u_2=v_2$.}
		\label{fig:endpoint-b}
	\end{subfigure}
	
	\medskip
	\begin{subfigure}{\textwidth}
		\centering
		\includegraphics[page=7]{figs/rep-gadgets}
		\caption{As $u_3>v_2$, the extensions of $U_3$ and $V_2$ overlap on the comparison blocker.}
		\label{fig:endpoint-c}
	\end{subfigure}
	\caption{The left-right-endpoint comparison gadget for two classes $U$ and~$V$.}
	\label{fig:endpoint}
\end{figure}

\begin{figure}[tbp]
	\centering
	\begin{subfigure}{\textwidth}
		\centering
		\includegraphics[page=9]{figs/rep-gadgets}
		\caption{The instance with values $u_i=v_i=i$ and $k=d+2$.}
		\label{fig:height-a}
	\end{subfigure}
	
	\medskip
	\begin{subfigure}{\textwidth}
		\centering
		\includegraphics[page=10]{figs/rep-gadgets}
		\caption{The selection of $U_2$ and $V_2$ is a solution, as $u_2=v_2$.}
		\label{fig:height-b}
	\end{subfigure}
	
	\medskip
	\begin{subfigure}{\textwidth}
		\centering
		\includegraphics[page=11]{figs/rep-gadgets}
		\caption{As $u_3>v_2$, both extensions cover the end of the comparison blocker for $U_3$.}
		\label{fig:height-c}
	\end{subfigure}
	
	\caption{The height-endpoint comparison gadget for two classes $U$ and~$V$. }
	\label{fig:height}
\end{figure}

\begin{figure}[tbp]
	\centering
	\begin{subfigure}{\textwidth}
		\centering
		\includegraphics[page=13]{figs/rep-gadgets}
		\caption{The complete instance for a cell with three tiles; $k=3d+2$.}
		\label{fig:lock-a}
	\end{subfigure}
	
	\medskip
	\begin{subfigure}{\textwidth}
		\centering
		\includegraphics[page=14]{figs/rep-gadgets}
		\caption{By selection gadgets, every class has its own class blocker.}
		\label{fig:lock-b}
	\end{subfigure}
	\caption{The index lock gadget. }
	\label{fig:lock}
\end{figure}

\begin{figure}[tbp]
	\ContinuedFloat
	\centering
	\begin{subfigure}{\textwidth}
		\centering
		\includegraphics[page=15]{figs/rep-gadgets}
		\caption{$q_L\le q_R$: the left-right-endpoint comparison of $L$ and~$R$.}
		\label{fig:lock-c}
	\end{subfigure}
	
	\medskip
	\begin{subfigure}{\textwidth}
		\centering
		\includegraphics[page=16]{figs/rep-gadgets}
		\caption{$q_R\le q_D$: the height-endpoint comparison of $R$ and~$D$.}
		\label{fig:lock-d}
	\end{subfigure}
	\caption[]{The index lock gadget (continued).}
\end{figure}

\begin{figure}[tbp]
	\ContinuedFloat
	\centering
	\begin{subfigure}{\textwidth}
		\centering
		\includegraphics[page=17]{figs/rep-gadgets}
		\caption{$q_D\le q_U$: the mirrored height-endpoint comparison of $U$ and~$D$.}
		\label{fig:lock-e}
	\end{subfigure}
	
	\medskip
	\begin{subfigure}{\textwidth}
		\centering
		\includegraphics[page=18]{figs/rep-gadgets}
		\caption{$q_U\le q_L$: the height-endpoint comparison of $L$ and~$U$.}
		\label{fig:lock-f}
	\end{subfigure}
	\caption[]{The index lock gadget (continued).}
\end{figure}

\begin{figure}[tbp]
	\ContinuedFloat
	\centering
	\begin{subfigure}{\textwidth}
		\centering
		\includegraphics[page=19]{figs/rep-gadgets}
		\caption{A solution: every class extends its rectangle of the tile with index~$2$.}
		\label{fig:lock-g}
	\end{subfigure}
	
	\medskip
	\begin{subfigure}{\textwidth}
		\centering
		\includegraphics[page=20]{figs/rep-gadgets}
		\caption{Conflicts in two comparison gadgets; the red parts are covered $d+1$ times.}
		\label{fig:lock-h}
	\end{subfigure}
	\caption[]{The index lock gadget (continued).}
\end{figure}

\begin{figure}[tbp]
	\centering
	\begin{subfigure}{\textwidth}
		\centering
		\includegraphics[page=21,scale=\cellsscale]{figs/rep-gadgets}
		\caption{The instance; every cell has the tiles $(1,1)$ and $(2,2)$, and $k=5d-1$.}
		\label{fig:cells-row-a}
	\end{subfigure}
	
	\medskip
	\begin{subfigure}{\textwidth}
		\centering
		\includegraphics[page=22,scale=\cellsscale]{figs/rep-gadgets}
		\caption{The comparison $b_{1,1}\le b_{1,2}$ of the right endpoints of~$R$ and the left
			endpoints of~$L'$.}
		\label{fig:cells-row-b}
	\end{subfigure}
	\caption{Two cells in a row, with the instance of \textsc{Grid Tiling with~$\le$} at the side; in
		(b), all parts outside the comparison between the cells are greyed out. Extended rectangles are
		outlined; of their extensions, only those of $R$, $L'$, and the blockers are shaded.}
	\label{fig:cells-row}
\end{figure}

\begin{figure}[tbp]
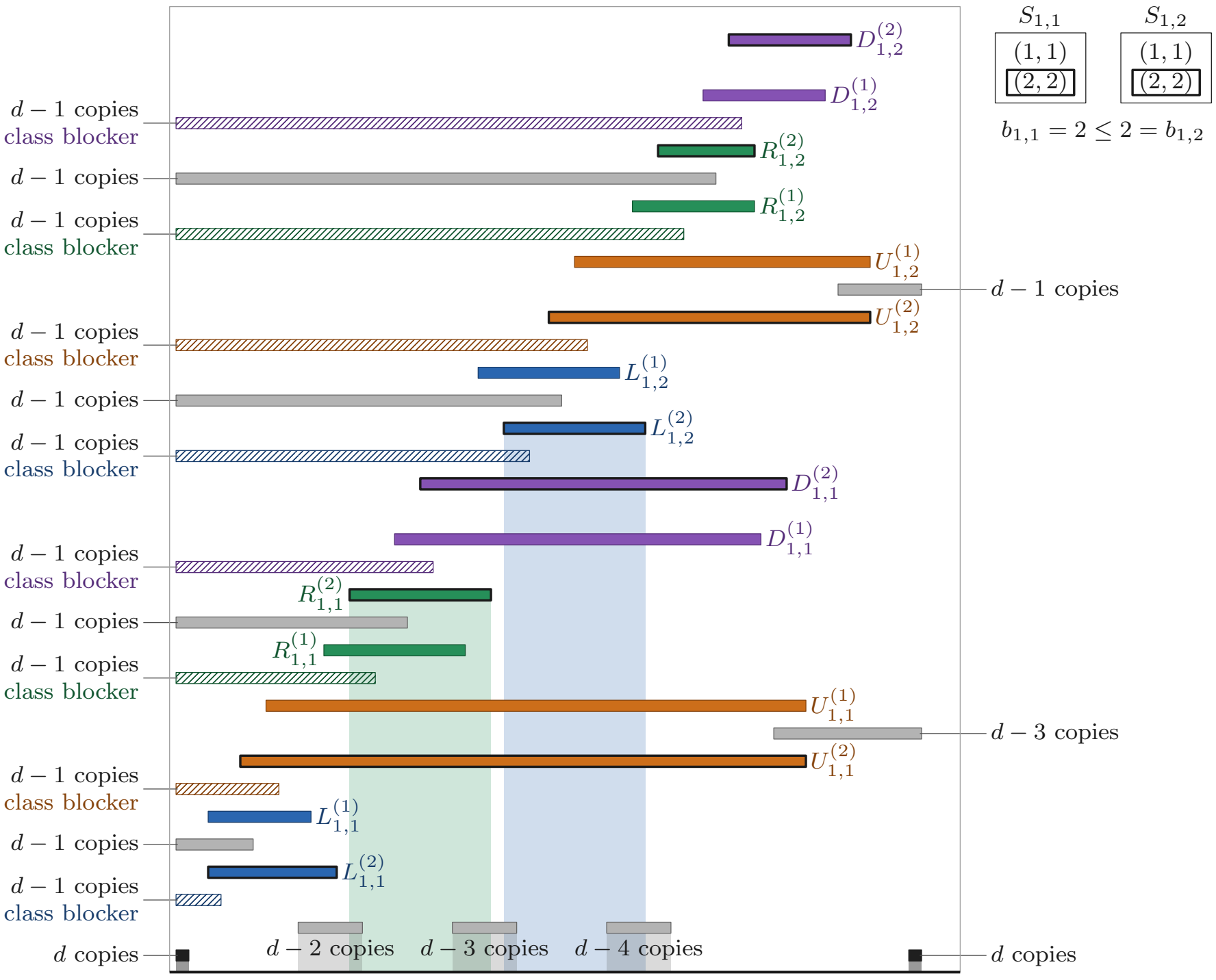

	\ContinuedFloat
	\centering
	\begin{subfigure}{\textwidth}
		\centering
		\includegraphics[page=23,scale=\cellsscale]{figs/rep-gadgets}
		\caption{A solution: both cells select their tile $(2,2)$.}
		\label{fig:cells-row-c}
	\end{subfigure}
	
	\medskip
	\begin{subfigure}{\textwidth}
		\centering
		\includegraphics[page=24,scale=\cellsscale]{figs/rep-gadgets}
		\caption{The first cell selects $(2,2)$ and the second $(1,1)$; the red part is covered $d+1$
			times.}
		\label{fig:cells-row-d}
	\end{subfigure}
	\caption[]{Two cells in a row (continued).}
\end{figure}

\begin{figure}[tbp]
	\centering
	\begin{subfigure}{\textwidth}
		\centering
		\includegraphics[page=25,scale=\cellsscale]{figs/rep-gadgets}
		\caption{The instance; every cell has the tiles $(1,1)$ and $(2,2)$, and $k=4d+1$.}
		\label{fig:cells-column-a}
	\end{subfigure}
	
	\medskip
	\begin{subfigure}{\textwidth}
		\centering
		\includegraphics[page=26,scale=\cellsscale]{figs/rep-gadgets}
		\caption{The comparison $a_{1,1}\le a_{2,1}$ of the heights of~$D_{1,1}$ and the right endpoints
			of~$U_{2,1}$.}
		\label{fig:cells-column-b}
	\end{subfigure}
	\caption{Two cells in a column, with the instance of \textsc{Grid Tiling with~$\le$} at the side;
		in (b), all parts outside the comparison between the cells are greyed out. Extended rectangles
		are outlined; of their extensions, only those of $D_{1,1}$, $U_{2,1}$, and the blockers are shaded.}
	\label{fig:cells-column}
\end{figure}

\begin{figure}[tbp]
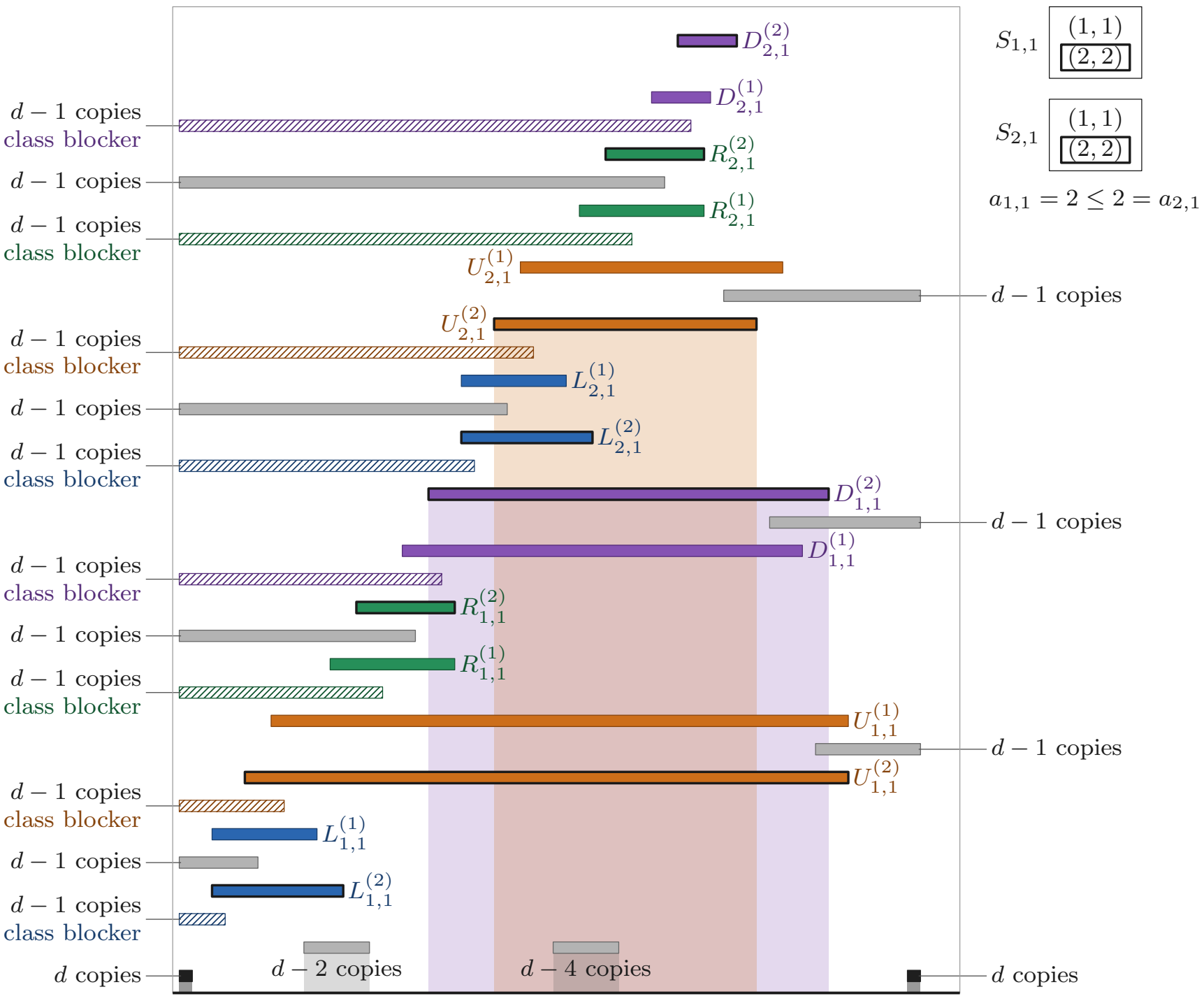

	\ContinuedFloat
	\centering
	\begin{subfigure}{\textwidth}
		\centering
		\includegraphics[page=27,scale=\cellsscale]{figs/rep-gadgets}
		\caption{A solution: both cells select their tile $(2,2)$.}
		\label{fig:cells-column-c}
	\end{subfigure}
	
	\medskip
	\begin{subfigure}{\textwidth}
		\centering
		\includegraphics[page=28,scale=\cellsscale]{figs/rep-gadgets}
		\caption{The first cell selects $(2,2)$ and the second $(1,1)$; the red part is covered $d+1$
			times.}
		\label{fig:cells-column-d}
	\end{subfigure}
	\caption[]{Two cells in a column (continued).}
\end{figure}

\end{document}